\documentclass{aa} 
\usepackage{natbib}
 \usepackage{color}
     \usepackage{xcolor}
\bibpunct{(}{)}{;}{a}{}{,}

\usepackage{graphicx}
\usepackage{wasysym}
\usepackage[colorlinks=true,linkcolor=blue,citecolor=blue]{hyperref}
\usepackage{txfonts}

\defcitealias{Burn+2026}{Paper I}
\begin{document} 

\title{From protoplanetary disks to the elemental diversity of planets}

\subtitle{II. An interplay of formation location, disk composition, and chemical interior-atmosphere equilibration shaping sub-Neptune compositions}

   \author{J. Polman
          \inst{1}
          \and
          R. Burn
          \inst{2}
          \and
          D. J. Bower          
          \inst{3}
          \and
          P. A. Sossi
          \inst{3}
          \and
          C. Mordasini
          \inst{1,4}
          }

   \institute{Division of Space Research and Planetary Sciences, Physics Institute, University of Bern, Gesellschaftsstrasse 6, 3012 Bern, Switzerland
         \and
        Laboratoire Lagrange, UMR7293, Université Côte d’Azur, CNRS, Observatoire de la Côte d’Azur, Boulevard de l’Observatoire, 06304, Nice Cedex 4, France
        \and
        ETH Zurich, Institute of Geochemistry and Petrology, Department of Earth and Planetary Sciences, Clausiusstrasse 25, 8092 Zurich, Switzerland
        \and
        Center for Space and Habitability, University of Bern, Gesellschaftsstrasse 6, 3012 Bern, Switzerland
             }
             
   \date{Received 8 July 2026; accepted 20 November 2026}

\abstract
{Sub-Neptunes are among the most interesting planets to study, and many developments in recent years have made characterising their atmospheres possible. Nonetheless, the formation pathway sub-Neptunes form through is still unclear. The study of the formation of sub-Neptunes is complicated by the compositional alteration their atmospheres are expected to go through. In this paper we combine tracking of the planetary composition during formation with chemical interior-atmosphere equilibration. We used the updated Bern planet formation model to track the composition of species in protoplanetary disks and their distribution between the core and envelope during accretion. We studied the effect of disk composition, entrapment, and the inclusion of soot on the metallicity, the C/O$_{\rm env}$ ratio, and other elemental ratios in the envelopes of sub-Neptunes. We performed chemical equilibration after formation in order to study whether formation or chemical equilibration determine the final atmospheric composition. We studied five groups of planets identified by formation location, namely, inside and outside of the water iceline for the disk composition without soot, inside the sootline, between the sootline and iceline, and outside of the water iceline for the disks with soot. We found the following envelope compositions from formation prior to equilibration. Without soot, the planets forming inside of the  water iceline emerge with lower envelope masses (envelope mass fraction of $\sim$$10^{-2}$), lower envelope metallicities, and C/O$_{\rm env}$ ratios of $\sim$1 resulting from accreted nebular gas. Outside of the water iceline, planets with a larger envelope mass fraction and a higher $Z$ are formed with low C/O$_{\rm env}$ ratios of $\sim$0.1, stemming from enrichment by planetesimals. With the inclusion of soot, soot-rich planets with C/O$_{\rm env}$ ratios between three and seven are formed between the sootline and the water iceline, while planets outside of the water iceline now also have a high C/O$_{\rm env}$$\sim$1. We find that the effect of entrapment on the composition of sub-Neptune atmospheres is small. Chemical equilibration strongly alters the atmospheric composition for some but not all groups. Planets forming inside of the iceline (respectively sootline) are strongly altered. These sub-Neptunes have low $Z$ from formation, with their envelope metallicity significantly increasing as a result of equilibration due to the partitioning of oxygen from the mantle into the envelope, while hydrogen dissolves into the mantle. Their C/O$_{\rm env}$ thereby also decreases. For disks without soot, this means that post equilibration, planets formed inside the iceline even have a lower C/O$_{\rm env}$ than those forming outside of it, inverting the relation from formation. For planets forming outside, and especially in the presence of soot, the impact  of equilibration is modest. Their C/O$_{\rm env}$ and $Z$ remain similar to the post-formation values because their envelopes (and thus elemental inventory) are more massive compared to the core, and their composition  already starts more equilibrated. This implies that formation still plays a large role in shaping the final composition, and different formation pathways can still be discerned. Work remains to be done on understanding the role of soot in protoplanetary disks and on understanding the conditions for and the effects of chemical equilibration.}

\maketitle
%

\section{Introduction}
In recent years the success of JWST (e.g. \citealp{Dyrek+2024_WASP107b,Piaulet+2024_GJ0927d}) has greatly improved our ability to characterise the atmospheres of exoplanets. This improvement has been most noticeable for sub-Neptunes, which were difficult to characterise previously due to their small size and the possible presence of clouds \citep{Kreidberg+2014_CloudsGJ1214b,Brande+2024_Clouds}. Even though the presence of certain species has been confirmed in the atmospheres of sub-Neptunes, determining the bulk composition remains challenging due to uncertainties over what observations imply for a planet's bulk composition (e.g. for K2-18b \citep{Madhusudhan+2023_K2-18b,Shorttle+2024_K218bSurface,Wogan+2024_K218bgasrich}) and uncertainties over how the composition of the atmosphere might have been altered after its formation, for example by atmospheric escape \citep{Kubyshkina+2024_EscapeIndepth,Louca+2025_EscapeInfluence}, rainout \citep{Vazan+2024_CompoRainout}, or chemical equilibration \citep{Schlichting+2022}. 
\newline
Sub-Neptunes are separated from smaller super-Earths by the radius valley \citep{Fulton+2017_RadiusValley,Fulton+2018_RadiusValley2}, that is likely ultimately shaped by mass loss due to photoevaporation \citep{Jin+2014,OwenSchlichting2024_PhotoCorePowered,Burn+2024_Photovalley}. A more gradual transition occurs from sub-Neptunes to larger gas giants, which have accreted large atmospheres consisting mainly of hydrogen and helium. The formation of sub-Neptunes is less well understood than that of other types of planets \citep{Mordasini+2024}. An open question regarding sub-Neptunes revolves around their formation location and extends to how much volatile material they accrete and how it relates to the atmospheric metallicity \citep{GuzmanMesa+2022}. The enhanced atmospheric metallicities observed in sub-Neptunes could be caused by the ablation of accreted planetesimals (e.g. \citealp{Mordasini+2016_Formation,Venturini+2016_FormationIceline,Pacetti+2022_FormationRatios}). Atmospheric metallicities could also be enhanced through the accretion of enriched disk gas as a result of the sublimation of inward-drifting pebbles (e.g.  \citealp{SchneiderBitsch2021_Pebbles1,SchneiderBitsch2021_Pebbles2,Danti+2023_PebblesPlanetesimals}). In recent years chemical interactions between the interior and atmosphere have been recognised as modifying the atmospheric composition after planet formation (e.g. \citealp{Schlichting+2022,Burn2024_Mdwarf,Heng+2025_MMW,Bower2025,Werlen+2025_COratiosubnep,Bower2025,Sossi2025,Cherubim+2025,Werlen+2026}).

To understand the formation and evolution of sub-Neptunes, considering the different processes that affect the composition is essential. Efforts are being made to improve the consistency across different atmospheric retrievals in order to make interpretations more transparent (e.g. \citealp{Welbanks+2025_DMDSReanalysis}). The use of planet formation models has focused more on tracking elemental abundances during the formation process \citep{Mordasini+2016_Formation, Turrini2021_TracingFormationHistory,Danti+2023_PebblesPlanetesimals}, an essential piece of the puzzle. Our understanding of protoplanetary disk composition and chemistry also continues to improve thanks to JWST. Several different molecular species have been observed (e.g. \citealp{VanDishoeck+2023_DiscObservations,Patapis+2025_TWA27disc}), and observations of abundant, gaseous hydrocarbons in inner disks \citep{Tabone+2023_first_Hydrocarbon_disk,Arabhavi+2024_HydrocarbonDisk} have hinted at the release of carbon from a moderately refractory phase termed 'soot'. It has become clear in recent years that the presence of soot could lead to either a significant increase or decrease in the carbon available during planet formation, depending on the location and time at which the planet forms \citep{VantHoff+2020,Bergin+2023_SootCompo,Houge+2025_Soot}. More detailed discussion of refractory carbon can be found in \citet{Burn+2026} 
(Paper I). Another process that could significantly impact disk and planet composition \citep{Ligterink+2024_EntrapmentEffect} is the physical entrapment of a species in the amorphous icy matrix of another species, often water, leading to a delayed release of the trapped species as temperatures increase. Entrapment has been observed in the Solar System (e.g. \citealp{Rubin+2023}), and it is a common occurrence in laboratory work \citep{Simon+2023_Entrapment,Kipfer+2024_Entrapment}. Moreover, indirect evidence has also been found in a protoplanetary disk \citep{Bergner+2024_EntrapmentDisk}.

In this study we model the formation of planets while tracking the abundances of elements accreted onto the planet. We also model interior-atmosphere chemical interactions, showing to what extent this can alter the elemental abundances in the atmosphere. We thus investigate to which extent the formation process itself and to which extent the interior evolution through chemical equilibration set the current day observable compositions (for a related recent work, see \citet{Steinmeyer+2026}).  We analyse several elemental ratios, not just focusing on the C/O ratio and overall metallicity, to understand how they are affected by disk chemistry, entrapment, and formation location. Studying these different processes helps us understand how each of them affects the planet and its atmosphere, which is essential to obtaining a holistic picture of planet formation \citep{Feinstein+2025}. 

This paper is organised as follows. In Sect. \ref{Sec:Method} we describe the planet formation model and the model used for chemical equilibration. In Sect. \ref{Sec:Results} we analyse the results of the formation model. We also analyse the role of the protoplanetary disk composition and the effect of entrapment. In Sect. \ref{Sec:Chem_eq} we focus on the impact of chemical equilibration on the composition of planetary atmospheres. In Sect. \ref{Sec:Discussion} we discuss some of the limitations of this work, and Sect. \ref{Sec:Summary} contains a summary of our findings.

\section{Method} \label{Sec:Method}
\begin{figure}
  \resizebox{\hsize}{!}{\includegraphics{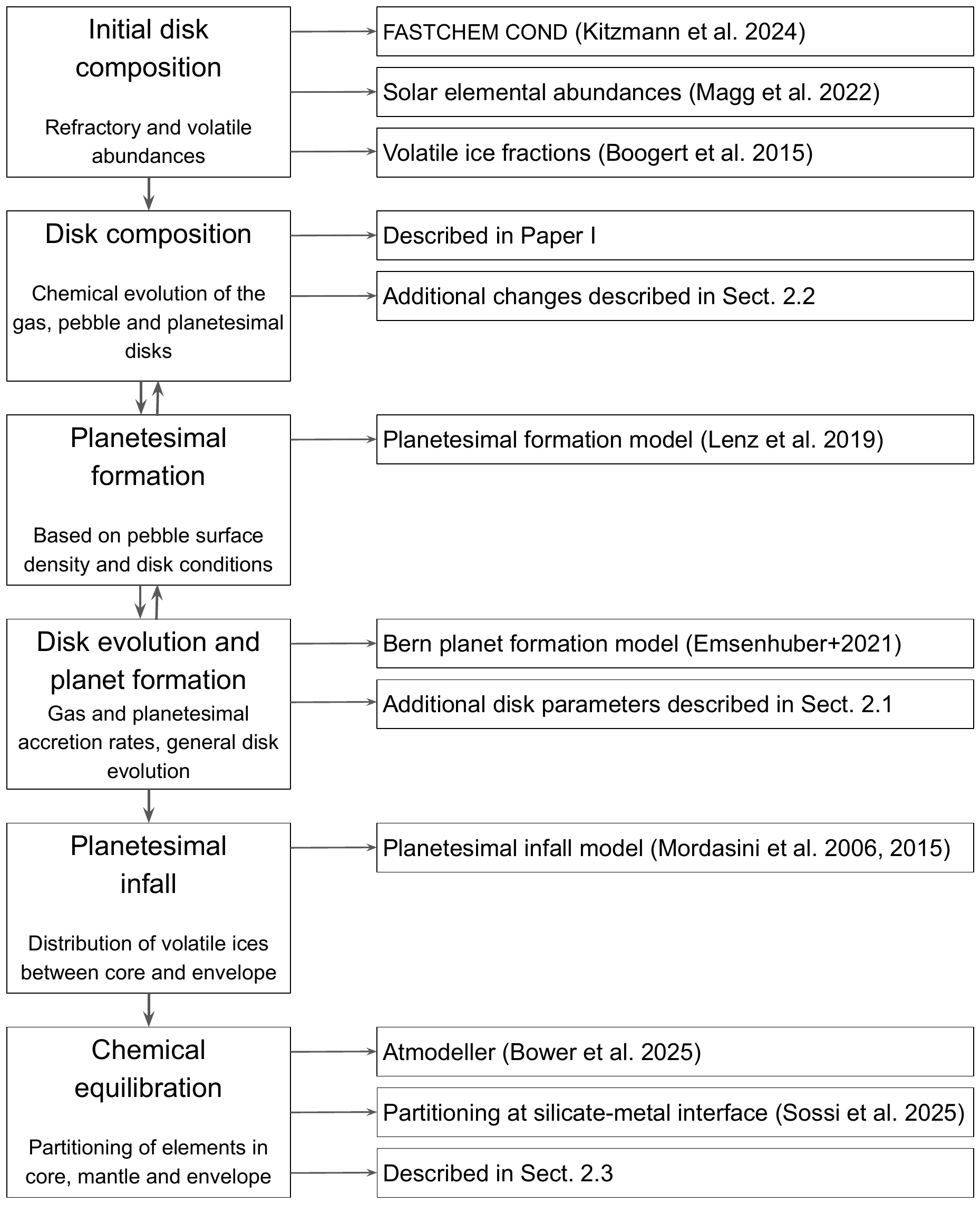}}
  \caption{Schematic overview showing the different parts of our model and the works the various parts of the model are based on.}
  \label{Fig:FigSystematicCode}
\end{figure}

An overview of the different parts of our model and where they are explained is shown in Fig. \ref{Fig:FigSystematicCode}. The disk is initiated based on the input parameters providing the general disk properties and its composition based on the abundances of volatile species and refractory elements. The composition of the disk evolves alongside the general evolution of the disk, with planetesimals forming based on the disk conditions where the local disk composition determines the planetesimal composition. The infall onto and destruction of planetesimals in the envelope determine the distribution of volatile ices between the core and envelope during formation. Chemical equilibration is performed after formation based on the composition of the planet. In the remainder of this section we discuss these processes in more detail.

\subsection{Bern planet formation and evolution model}

We used the Generation 3 Bern planet formation model \citep{Emsenhuber+2021_NGPPS1} with the inclusion of the update to the tracking and evolution of the composition in the protoplanetary disk and planet as described by \citetalias{Burn+2026}. The newly added composition model uses a two-population approach to dust and pebble evolution with consistent entrainment of dust in photoevaporative winds \citep{Birnstiel+2012,Voelkel+2020,Burn+2022}, which now also evolves tracer fluids for each volatile species in solid (ice) and gas phase. The solid and gas species are coupled via sublimation and condensation. Additional changes from the method of \citet{Emsenhuber+2021_NGPPS1} are the inclusion of planetesimal formation following the model of \citet{Lenz+2019_Planetesimalformation} and the method used for planetesimal accretion, for which we followed \citet{Mordasini+2015}. Physics and free parameters that are not discussed remain unchanged from \citet{Emsenhuber+2021_NGPPS1}.

We incorporated the formation of planetesimals with a radius of 300 meters in the pebble disk using the formation model of \citet{Lenz+2019_Planetesimalformation}, where the pebble trapping efficiency parameter $\epsilon$ was set to 0.05. The planetesimals inherit their composition from the local dust and pebble composition, with the planetesimal composition thus evolving over time. Given the efficiency of planetesimal accretion at the smaller orbital distances and lower planetary masses of interest here \citep{2021AA645A131V}, we only considered planetesimal accretion and did not include pebble accretion in this first work. The viscous $\alpha$ parameter was set to $\alpha=10^{-3}$, with the vertical diffusion coefficient, $\alpha_t$, set to $10^{-4}$. The effects of magnetohydrodynamic wind-driven disk evolution \citep[e.g.][]{Weder2023} will be studied in future work. The pebble fragmentation velocity, $v_{f}$, was set at $v_{f}$=1 m s$^{-1}$. We followed the method of \citet{Clarke+2001_InternalPhotoevap} for the internal photoevaporation. We set the external photoevaporation rate at 40 G$_{0}$ using the method of \citet{Haworth+2018_ExternalPhoto}, where we chose the value such that the disk lifetimes are in agreement with \citet{Burn+2021_NGPPS4}. The planet formation model runs for 20 Myr.

We tracked the composition of the accreted material during formation, but we used a simplified method to model the structure of the planet. In the envelope the equations of state of \citet{Chabrier+2021_HHeEOS} for a mixture of hydrogen and helium were used to model the accreted hydrogen and helium, while the equations of state of \citet{Haldemann+2020_H2OEOS} for water were used to model the other accreted species, representing the $Z$ component of the envelope. We assumed that H-He and $Z$ homogeneously mix. In other words, at a given time, $Z$ is radially constant, but can vary temporally. The core density was determined using BICEPS \citep{Haldemann+2024}. The core radius was determined based on the mass, the volatile mass fraction, and the iron mass fraction. The core was assumed to have a constant temperature of 3000 K.

\subsubsection{Accretion}
The solid material is accreted by protoplanets accreting planetesimals in the disk using a statistical approach to planetesimal accretion and their dynamical evolution \citep{Fortier+2013_planetesimalacc}. In practice this means that we followed the evolution of the planetesimals surface density and dynamical state (eccentricity and inclination) on a one-dimensional radial grid. We followed the method described in Sect. 5.7 of \citet{Mordasini+2015} to model the destruction of planetesimals as they are accreted into a planetary envelope. We explicitly integrate the trajectories of planetesimals flying through the (proto)planetary envelope, considering the ablation and fragmentation of planetesimals, processes that are dependent on the composition, size, and trajectory of the object being accreted, and on the size of the envelope of the protoplanet \citep{Podolak1988,Iaroslavitz+2007}. The refractory component will always be accreted onto the core, while the volatile component will be distributed between the core and envelope depending on how much of the planetesimal is ablated during the interaction with the envelope. At each timestep we solved the interior structure. This yields the gas accretion rate, the pressure-temperature structure of the envelope, the luminosity, and the radius. Gas is always accreted onto the envelope.

\subsubsection{Initial conditions and choice of parameters}
The physical disk conditions were based on those used by \citet{Burn+2021_NGPPS4}. The central star in our models was an M-dwarf of 0.4 M$_{\astrosun}$. This choice was made because most well-characterised sub-Neptunes orbit lower mass stars. For example the sub-Neptunes TOI-270 d \citep{Benneke+2024_TOI270d}, K2-18b \citep{Madhusudhan+2023_K2-18b}, and GJ 9827 d \citep{Piaulet+2024_GJ0927d} are found around stars with masses of 0.40, 0.36, and 0.65 M$_{\astrosun}$ respectively. Each of our simulations started with a single 0.01 M$_\oplus$ planetary embryo. We opted for single embryo simulations so that we could ignore collisions and close encounters, thus enabling us to focus on base relations between the formation location and the composition of planets without the random element introduced by N-body interactions. The starting orbital separation was varied from 10$^{-0.3}$ to 10$^{1.2}$ AU ($\sim$0.5 to $\sim$16 AU) in steps of 0.1 dex. The starting gas disk mass was varied from 10$^{-2}$ to 10$^{-1.1}$ M$_{\astrosun}$ (0.01 to $\sim$0.08) also in steps of 0.1 dex. The characteristic disk radius at the start of the simulation was fixed at 30 AU, which is approximately the median value of the observation-informed distribution used in \citet{Burn+2021_NGPPS4}. In this study we focused solely on sub-Neptunes with masses between 2 and 15 earth masses, in line with previous studies (e.g. \citealp{Werlen+2025b}). 

\subsection{Composition}
We considered several different disk compositions. The nominal case contains amorphous carbon, that is fully treated as a refractory (see \citetalias{Burn+2026}
for a potential volatilisation mechanism not included here). Besides an additional H$_2$S-rich case with more sulfur in volatile H$_2$S, we also considered a case with soot replacing amorphous carbon, that is treated as a volatile. We also considered the entrapment of volatiles in less volatile ices.

\subsubsection{Nominal disk composition}
\begin{table}
\caption{Abundance of the volatile species relative to H and the mass fractions of refractory oxygen, nitrogen, and sulfur at the initiation of the disk for the nominal, the H2S-rich, and the soot-bearing disk compositions.}
\label{tab:Composition_models}
\centering
\begin{tabular}{c|c|c|c}
\hline
\hline
Species            & Nominal & H$_2$S-rich & Soot-bearing                  \\ \hline
H$_2$O  & 1.68 $\times$ 10$^{-4}$ & 1.68 $\times$ 10$^{-4}$ & 3.07 $\times$ 10$^{-4}$   \\ \hline
CO &  6.17 $\times$ 10$^{-5}$ & 6.17  $\times$ 10$^{-5}$ & 8.03 $\times$ 10$^{-5}$  \\ \hline
CO$_2$ & 5.62 $\times$ 10$^{-5}$ & 5.62 $\times$ 10$^{-5}$ & 2.93 $\times$ 10$^{-5}$   \\ \hline
CH$_4$ & 1.03 $\times$ 10$^{-5}$ & 1.03 $\times$ 10$^{-5}$ & 1.34 $\times$ 10$^{-5}$    \\ \hline
H$_2$S & 1.64 $\times$ 10$^{-6}$ & 1.59 $\times$ 10$^{-5}$ & 1.64 $\times$ 10$^{-6}$    \\ \hline
N$_2$ & 3.13 $\times$ 10$^{-5}$ & 3.13 $\times$ 10$^{-5}$ & 4.28 $\times$ 10$^{-5}$   \\ \hline
NH$_3$ & 6.72 $\times$ 10$^{-6}$ & 6.72 $\times$ 10$^{-6}$ & 2.40 $\times$ 10$^{-6}$    \\ \hline
CH$_3$OH & 1.71 $\times$ 10$^{-5}$ & 1.71 $\times$ 10$^{-5}$ & 2.23 $\times$ 10$^{-5}$  \\ \hline
Soot & - & - & 2.18 $\times$ 10$^{-4}$ \\ \hline
Refractory O & 3.68 $\times$ 10$^{-3}$ & 3.68 $\times$ 10$^{-3}$ & 1.45 $\times$ 10$^{-3}$  \\ \hline
Refractory N & 3.66 $\times$ 10$^{-4}$ & 3.66 $\times$ 10$^{-4}$ & - \\ \hline
Refractory S & 4.67 $\times$ 10$^{-4}$ & 1.08 $\times$ 10$^{-5}$ & 3.28 $\times$ 10$^{-4}$ \\ \hline
\end{tabular}
\end{table}

For our base case, the volatile species included were H$_2$O, CO, CO$_2$, CH$_4$, H$_2$S, N$_2$, NH$_3$, and CH$_3$OH. For the sublimation and condensation of H$_2$S we used the binding energy and pre-exponential factor derived by \citet{Santos+2025_H2Slab} from lab experiments for H$_2$S-H$_2$O. For the other species we used the values collected by \citet{Fray+2009_sublimationcoeffs}. When soot is included in the volatile species we used the saturation pressure coefficients of C$_{16}$H$_{10}$ (pyrene), as given by \citet{Goldfarb2013_Pyrenecoeffs}. Pyrene can in this case be seen as representative of the stable particles making up soot \citep{Kress+2010_Pyrenesoot}. Species do not react with each other after the protoplanetary disk is initialised. We also did not model the destruction of soot that is expected at high temperatures. The refractory species are not explicitly tracked, because the composition of the refractory material is identical throughout the disk and the planet. 

For the nominal initial disk compositions, we assumed a solar metallicity disk, using the solar values of \citet{Magg+2022_SolarAbundances}, with a dust to gas ratio of 0.015. We assumed that 60\% of carbon is stored in amorphous carbon, based on measurements of the interstellar medium \citep{MishraLi2015_ISMCarbon}. This amorphous carbon is treated as refractory, meaning it will always be accreted onto the core during formation.

The initial abundances of the species CO, CO$_2$, CH$_4$, NH$_3$, and CH$_3$OH were based on the ice fractions as found in low-mass, young star forming regions  with ratios relative to H$_2$O of 0.18, 0.28, 0.05, 0.03, and 0.04 respectively \citep{Boogert+2015_IceFractions}. 
The abundances of the other species were determined using \textsc{fastchem cond} \citep{Kitzmann+2024_FastchemCond}. A temperature is given at which all species were assumed to be in chemical equilibrium. The disk composition is given by the abundances of the different species at this temperature, under the assumption that solids do not react with gas below this temperature. For our nominal model, we assumed a temperature of 580 K, i.e. below the condensation temperature of the refractory troilite (FeS) to ensure that 90\% of sulfur is stored in FeS and the remaining 10\% of sulfur in H$_2$S, in line with estimates of the refractory sulfur fraction from photospheric measurements of B- and F-stars \citep{Kama+2019_DiskSulfur}. We also used a H$_2$S-rich disk composition for which we assume a temperature of 1100 K. For this model nearly all sulfur is stored in H$_2$S since this temperature is significantly higher than the sublimation temperature of FeS. The difference in the abundance of the other volatiles is negligible.

\subsubsection{Inclusion of soot}
We also considered a disk composition explicitly containing soot. Including soot as a volatile species means that it is not automatically added to the core, but can also be accreted onto the envelope. This seems to be a reasonable assumption, considering the relatively low temperature of $\sim$500 K (e.g. \citealp{Li+2021_Soot,Bergin+2023_SootCompo}) at which soot is destroyed compared to other refractory species. We did not model the destruction of soot in the protoplanetary disk, instead we treated it the same way as the other volatile species, allowing for both sublimation and condensation of soot. Since soot is treated as a volatile, it can be accreted onto the core or envelope as determined by the planetesimal infall model. We considered soot consisting of C$_{1}$H$_{0.77}$O$_{0.14}$N$_{0.035}$S$_{0.02}$, following \citet{Bergin+2023_SootCompo} based on meteorite measurements \citep{Alexander+2007_SootMeteorite,Alexander+2017_SootMeteorite,Glavin+2018_SootMeteorite}. The soot also contains 60\% of the carbon budget, which was stored in amorphous carbon for the other disk compositions. We used the same method as for the nominal disk composition, except that the soot was added afterwards. The elements for the soot are taken from the refractory budget when possible, and then proportionally from the other volatile species. The abundances of the volatiles for the different models are shown in Tab.\ref{tab:Composition_models}.

\subsubsection{Entrapment of volatiles in ices}
We did not include entrapment in our standard model, instead choosing to study it separately. Trapping can significantly alter the C/O ratio in the disk \citep{Ligterink+2024_EntrapmentEffect,Williams+2025}, potentially changing the composition of forming planets. Indirect evidence of entrapment has been observed in protoplanetary disks \citep{Sturm+2023_EntrapmentDisk,Bergner+2024_EntrapmentDisk}, but the observational data is limited to a few species. Disk observations also do not relate to trapping efficiencies directly, only providing the ratio between the trapped material and the ice it is trapped in. To calculate trapping efficiency requires making assumptions about the initial abundance ratio of the different ices. Laboratory experiments provide significantly more data, but it is unclear to what extent they reflect the conditions in protoplanetary disks. It has also been shown that including additional species changes trapping efficiencies \citep{Kipfer+2024_Entrapment}, further complicating the picture. Laboratory experiments have also made it clear that the entrapment efficiency depends on the abundance ratio of the ices. We chose to only include the entrapment of species in CO$_2$ and H$_2$O for which efficiencies have been measured in laboratory experiments. Other species would likely also be trapped in CO$_2$ or H$_2$O, but we did not consider them here. We slightly lowered the measured trapping efficiencies for species that can be trapped in both CO$_2$ and H$_2$O since these likely affect each other. We considered the abundance ratios of the species at the initiation of the disk when deciding the trapping efficiencies that we used and we kept the trapping efficiencies the same across the different compositional models. The entrapment efficiencies we used are shown in Tab. \ref{tab:Entrapment values}.

\begin{table*}[]
\caption{Trapping efficiencies used in our model when entrapment is included.}
\label{tab:Entrapment values}
\centering
\begin{tabular}{ccc}
\hline
\hline
\multicolumn{1}{c|}{Trapped species} & \multicolumn{1}{c|}{Efficiency} & Reference               \\ \hline
\multicolumn{3}{c}{trapping in H$_2$O ice \qquad \qquad \qquad \qquad \qquad \qquad \qquad \qquad \qquad \qquad \qquad \qquad \qquad \qquad \qquad \qquad}  \\ \hline
\multicolumn{1}{c|}{CO$_2$} & \multicolumn{1}{c|}{0.4} & \citet{Fayolle+2011_Entrapment,Santos+2025_H2Slab}  \\ \hline
\multicolumn{1}{c|}{CO} & \multicolumn{1}{c|}{0.1} & \citet{Fayolle+2011_Entrapment,Simon+2023_Entrapment,Pesciotta+2024_Entrapment,Kipfer+2024_Entrapment} \\ \hline
\multicolumn{1}{c|}{CH$_4$} & \multicolumn{1}{c|}{0.4} & \citet{Simon+2023_Entrapment} \\ \hline
\multicolumn{1}{c|}{N$_2$} & \multicolumn{1}{c|}{0.2} & \citet{Simon+2023_Entrapment,Kipfer+2024_Entrapment}  \\ \hline
\multicolumn{1}{c|}{H$_2$S} & \multicolumn{1}{c|}{0.85} & \citet{Santos+2025_H2Slab} \\ \hline
\multicolumn{3}{c}{trapping in CO$_2$ ice \qquad \qquad \qquad \qquad \qquad \qquad \qquad \qquad \qquad \qquad \qquad \qquad \qquad \qquad \qquad \qquad}  \\ \hline
\multicolumn{1}{c|}{CO} & \multicolumn{1}{c|}{0.1} & \citet{Fayolle+2011_Entrapment,Simon+2023_Entrapment,Pesciotta+2024_Entrapment,Kipfer+2024_Entrapment} \\ \hline
\multicolumn{1}{c|}{CH$_4$} & \multicolumn{1}{c|}{0.2} & \citet{Simon+2023_Entrapment} \\ \hline
\multicolumn{1}{c|}{N$_2$} & \multicolumn{1}{c|}{0.15} & \citet{Simon+2023_Entrapment,Kipfer+2024_Entrapment}  \\ \hline
\end{tabular}
\end{table*}

\subsection{Chemical equilibration} \label{Sec:Chem_eq}
Energy deposition into planetary interiors during accretion can produce large-scale melting that drives efficient partitioning of elements between a metallic phase (an iron-bearing ``geophysical'' core), a silicate phase (the mantle), and a surrounding gas phase (the envelope). This process redistributes elements between planetary reservoirs, thereby enabling each reservoir to derive its own distinct chemical signature based on equilibrium thermodynamics. Notably, this can drive the chemical composition of the envelope, which is relevant for interpreting observations, away from the bulk composition acquired during formation. We performed chemical equilibration on the final planetary structures determined at the end of the formation simulations.

We devised our equilibration model to honour the constraints provided by both material delivery during formation as well as subsequent planetary differentiation, making it a partial rather than full equilibrium model. In this regard, H, He, C, N, and S delivered to the envelope can either remain in the `gaseous' envelope or enter the silicate mantle (assumed to be liquid) by dissolution. Conversely, elements that are delivered to the astrophysical core\footnote{In astrophysical (in particular planet formation and interior structure) literature, the expression 'core' is used to designate the part of a planet consisting of high Z material (typically iron, silicates, and water), as opposed to hydrogen/helium. In geophysics, the `core' designates in contrast the iron-rich part only, as opposed to a silicate mantle.} (condensed phases) during formation---Fe, Si, Ni, and S---partition into either a metallic or silicate phase, representing the iron core or silicate mantle, respectively, but not the envelope. By contrast, Al, Ca, and Mg are treated as refractory lithophile elements and therefore only reside in the mantle following equilibration. C, H, and N, as well as refractory elements not considered by the model delivered to the astrophysical core do not participate in reaction chemistry, but their mass contribution to the astrophysical core is accounted for.

To perform chemical equilibration, the total oxygen budget of the planet, as delivered during formation, is distributed between the gaseous, metallic, and silicate phases until a self-consistent redox structure is established across the gas--silicate and silicate--metal interfaces, quantified relative to the iron--w\"ustite buffer. This is achieved through an iterative redistribution of oxygen between the gas, silicate, and metallic reservoirs until the local redox states at each interface, expressed as oxygen fugacity offsets relative to the iron--w\"ustite buffer, are mutually consistent with a single conserved oxygen inventory. Partitioning at the silicate--metal interface is computed using an exchange reaction model \citep{Sossi2025}, with pressure--temperature conditions fixed at 100 GPa and 4200 K, near the upper limit of current experimental validation. Partitioning of gaseous species at the silicate--gas interface is computed using \texttt{Atmodeller} \citep{Bower2025}, assuming a surface temperature of 3000 K and accounting for the dissolution of H-, He-, and C-bearing species in the silicate mantle through solubility laws.

We assume a surface temperature of 3000~K rather than the post-formation core--envelope temperature (median $\approx 6200$~K), which for most planets ($\approx$70\%) exceeds the metal--silicate equilibration temperature at the core--mantle boundary (4200~K) and lies far beyond the range of the solubility calibrations. Similarly, the pressure at the base of the envelope from the formation model is not directly used, because the formation model does not account for the dissolution of volatiles into the mantle. That pressure is therefore likely an overestimate of the interface pressure once dissolution is included. Instead, the surface pressure is computed self-consistently from the mass of the gas envelope remaining after equilibration, using a thin-atmosphere approximation. The envelope conditions from the formation model are therefore coupled to the equilibrium calculation mostly in a time-integrated sense, through the elemental abundances delivered to the envelope and astrophysical core over the course of formation.

The species considered in each phase are as follows: the envelope (13 species)---O$_2$, NO, SO, SO$_2$, SO$_3$, S$_2$, H$_2$, H$_2$O, He, CO, CO$_2$, CH$_4$, and N$_2$; the silicate mantle (six oxides)---Al$_2$O$_3$, CaO, MgO, NiO, SiO$_2$, and FeO, where sulfur is additionally treated stoichiometrically as SO; the dissolved volatiles in the silicate mantle (six species)---H$_2$, H$_2$O, He, CO, CO$_2$, and CH$_4$; and the metallic core (five elements)---Fe, Ni, Si, S, and O. A complete description of the chemical equilibrium model is presented in Appendix~\ref{app:extra_equilibration}.

Our method combines several elements that have not been combined previously. Combining the tracking of the planetary composition during formation with chemical equilibration provides a powerful insight into the impact of both formation and chemical equilibration on planets we might observe. Studying different disk compositions, as well as the inclusion of entrapment, gives an indication of the spread in planetary parameters that is possible depending on planetary disk conditions.

\section{Results: Compositions resulting from formation without equilibration} \label{Sec:Results}
In this section we present the results of the formation model. We ran 960 simulations in total, with 481 of these simulations forming sub-Neptunes with masses between 2 and 15 Earth masses. Planets that form too far in or out do not reach 2 Earth masses, while planets that form in massive disks often grow into gas giants. Our approach of varying the initial conditions leads to a distribution of final states. Inherent to this approach is the convolution of differing initial parameters leading to a given final state; however, it permits characterisation of the diversity potentially occurring in nature. In this work, we use the one-embryo-per-disk approximation. N-body interactions would lead to broader distributions in final states (Sect. \ref{sect:singleembryo}).   

We focus our analysis on five groups of planets that primarily correspond to their formation location relative to icelines: in the nominal disk composition case, group N1 inside of the water iceline and group N2 outside of it. For the soot disk composition, group S1 inside of the sootline, S2 between sootline and water iceline, and S3 outside of the water iceline. The planets in each group are determined based on the C/O$_{\rm env}$ ratio and the envelope mass fraction, to both exclude outliers from the groups and to provide clearer criteria for group membership since icelines have a non-zero width and their location is dependent on the disk mass and age.

\subsection{Nominal disk composition} \label{Sec:Standard_Model}
\begin{figure*} 
\centering
   \includegraphics[width=17cm]{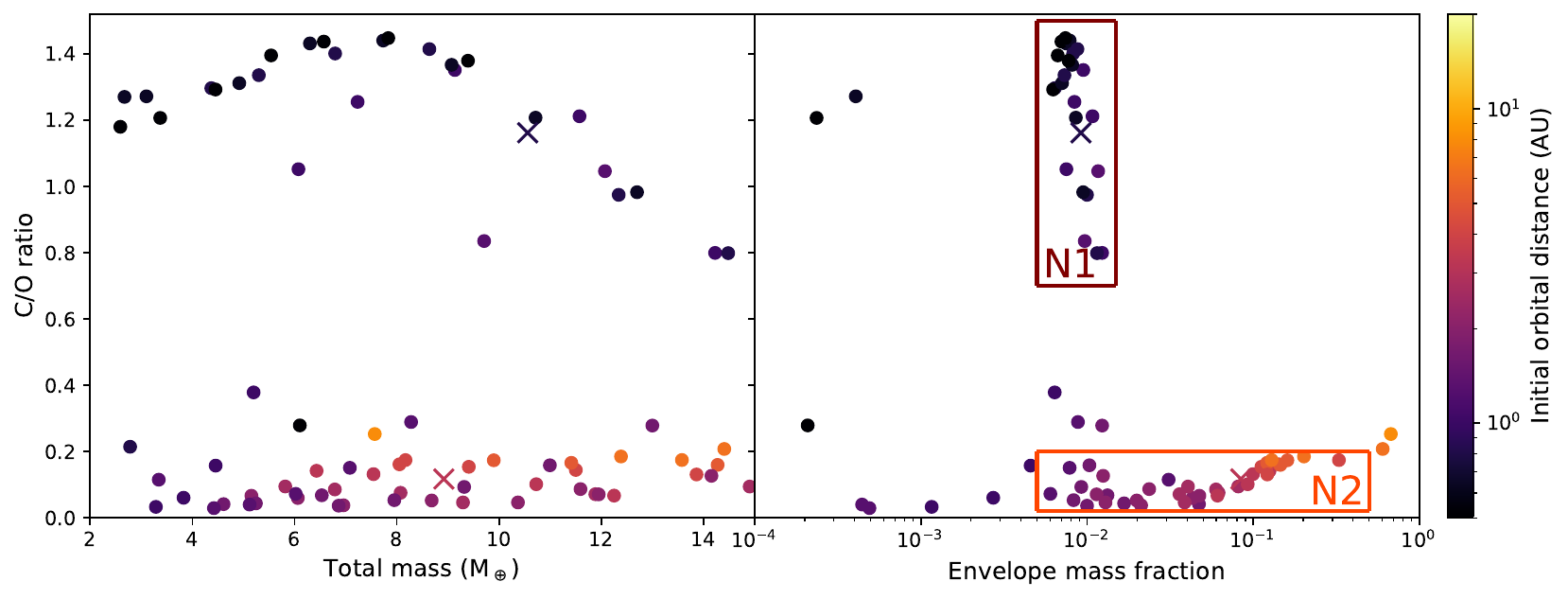}
     \caption{Total mass (left) and envelope mass fraction (right) plotted against the C/O$_{env}$ ratio for planets formed with our nominal disk composition. The colour indicates the initial orbital distance of the protoplanet. The boxes indicate the groups of planets N1 and N2. Group N1 consists of planets that formed inside the water iceline, with low envelope mass fractions of $5\cdot10^{-3}$ to $1.5\cdot10^{-2}$ and C/O$_{\rm env}$ ratios of 0.7 to 1.5. Group N2 consists of planets that formed outside of the water iceline, with envelope mass fractions of $5\cdot10^{-3}$ to $5\cdot10^{-1}$ and C/O$_{\rm env}$ ratios of 0.02 to 0.2. The crosses indicate the planets shown in Fig. \ref{Fig:Fig2_COratio_formation_comparison}.}
     \label{Fig:Fig1_COratio_Mtot+Menv}
\end{figure*}

We first analysed the sub-Neptunes formed with our nominal disk composition without entrapment and without equilibration. The total mass and the envelope mass fraction (f$_{\rm env}$) of the formed sub-Neptunes are plotted versus the C/O$_{\rm env}$ ratio in Fig. \ref{Fig:Fig1_COratio_Mtot+Menv}. We find that the planets can be separated into two main groups, group N1 and N2, that are also indicated in the figure. Group N1 consists of planets that form with envelope mass fractions around 10$^{-2}$ with supersolar C/O$_{\rm env}$ ratios, with many having a C/O$_{\rm env}$ ratio larger than 1. These sub-Neptunes form within the water ice-line. Group N2 consists of planets spanning a wide range of envelope mass fractions, with subsolar C/O$_{\rm env}$ ratios mostly below 0.2, forming primarily outside of the water ice-line. As found previously for other planet types \citep[e.g.][]{Mordasini2016_Formation}, this illustrated the importance of the formation location for the physical properties and the chemical composition, setting the overall elemental inventory for later evolution, for example, via core-mantle-envelope equilibration.

\begin{figure}
  \resizebox{\hsize}{!}{\includegraphics{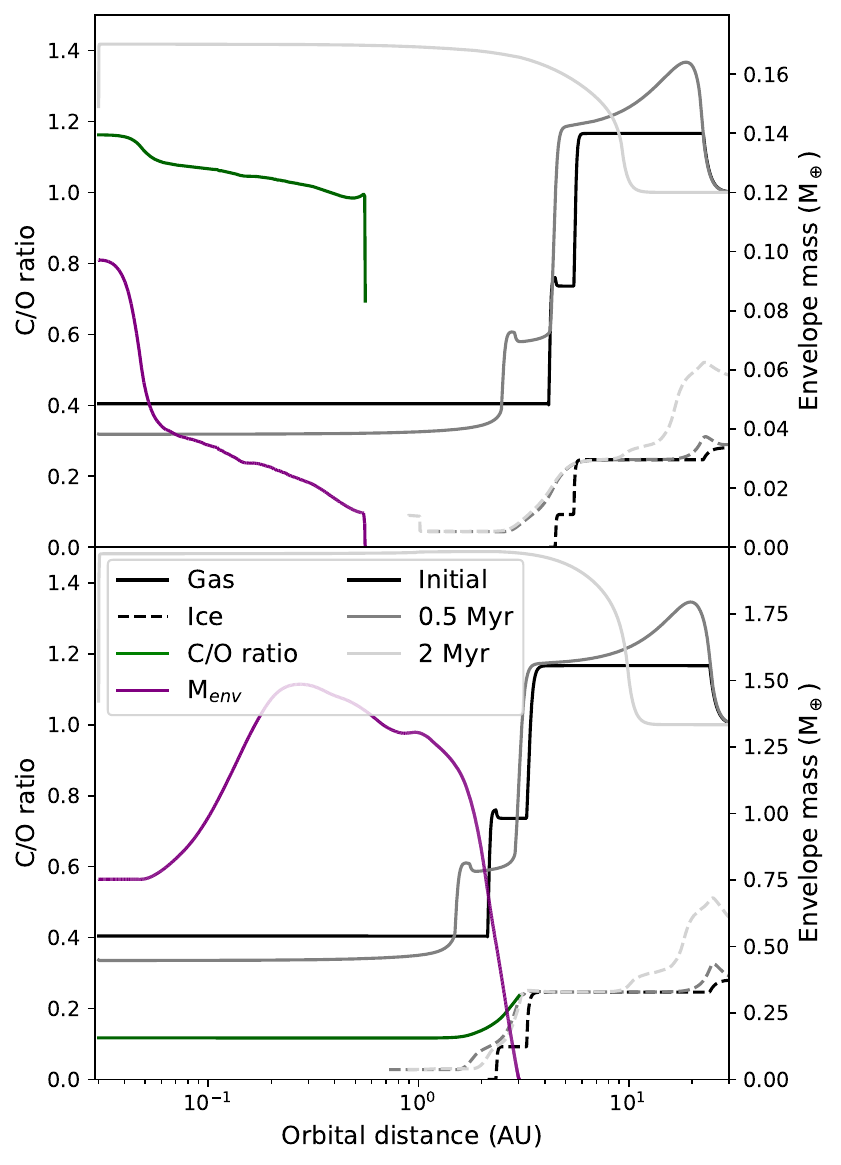}}
  \caption{Ratio of C/O$_{\rm env}$ and envelope mass of two forming planets as well as the C/O ratio of the gas and planetesimal ice in the disk. The C/O ratios belong to the y-axis on the left, and the envelope masses belong to the y-axis on the right. The upper and lower panels show the planets indicated by the upper and lower cross in Fig. \ref{Fig:Fig1_COratio_Mtot+Menv}, respectively. For clarity, the planet data from before the planets reach an envelope mass larger than 10$^{-3}$ M$_\oplus$ has been removed. The planet in the upper (lower) panel forms inside (outside) the water iceline, resulting in a lower (higher) envelope mass and high (low) C/O, as the composition is dominated by accreted gas (solid ices from planetesimals dissolved in the envelope).  }
  \label{Fig:Fig2_COratio_formation_comparison}
\end{figure}

The origin of these two groups can be understood through Fig. \ref{Fig:Fig2_COratio_formation_comparison}, which shows the C/O ratio in the disk and in the planetary envelope during formation for a planet from each of the two groups. The disk gas C/O ratio initially decreases due to the evaporation of water-rich pebbles, before becoming supersolar as the water vapour has accreted onto the star and is replaced by large C/O ratio gas from further out, reaching values larger than 1 within 10 AU after 2 Myr, with the C/O ratio almost exclusively determined by the CO and CH$_4$ abundance in the gas phase. This is in line with the results of \citet{Mah+2023}, who describe this effect in detail (see also \citetalias{Burn+2026} for detailed discussion). Sub-Neptunes' compositions are dominated by the accreted solids, but due to the absence of icy volatiles, group N1 planets have envelopes consisting purely of gas accreted from the local disk. This gas has a large C/O ratio by the time the planets are massive enough to accrete significant amounts of gas. Group N2 forms farther out, with the C/O$_{\rm env}$ ratio largely determined by that of the volatile disk ice that they accrete. Planets
within group N2 that formed further out tend to have larger envelope mass fractions due to accreting more ice that sublimates in the envelope and enriches it. They also have higher C/O$_{\rm env}$ ratios as a result of accreting ice with a C/O ratio of 0.25 beyond the CO$_2$ iceline. We find that nearly all formed sub-Neptunes migrate to the inner disk edge, which can be explained by the fact that we run single embryo simulations. The effect of this is further discussed in Sect. \ref{sect:singleembryo}.

We find that, even at small envelope masses, accreted planetesimals get completely dissolved in the envelope. As a result volatile ices from planetesimals get fully accreted into the envelope from an early stage. The planets accrete additional gas with C/O ratios greater than 1 later on, but the effect on the C/O ratio of the envelope is limited, at least in our approximation that envelopes mix homogeneously. This is because the gas consists mainly of hydrogen and helium, limiting the extent to which this low metallicity gas can alter the C/O ratio in the envelope, which was set by the substantial accretion of ice. The C/O ratios shown in Fig. \ref{Fig:Fig2_COratio_formation_comparison} are in line with those found by previous studies (e.g. \citealp{Oeberg2011_COratios,Molliere+2022_FormationAtmo}), although it should be noted that the C/O ratio of ices shown here tends to be lower than the C/O ratio of all solids, ices, and refractory species, combined. This is because the part locked in the core, that is the refractory species, have a supersolar C/O ratio for the nominal disk composition. 

\subsection{The role of the disk composition}
\begin{figure*}
\centering
  \includegraphics[width=17cm]{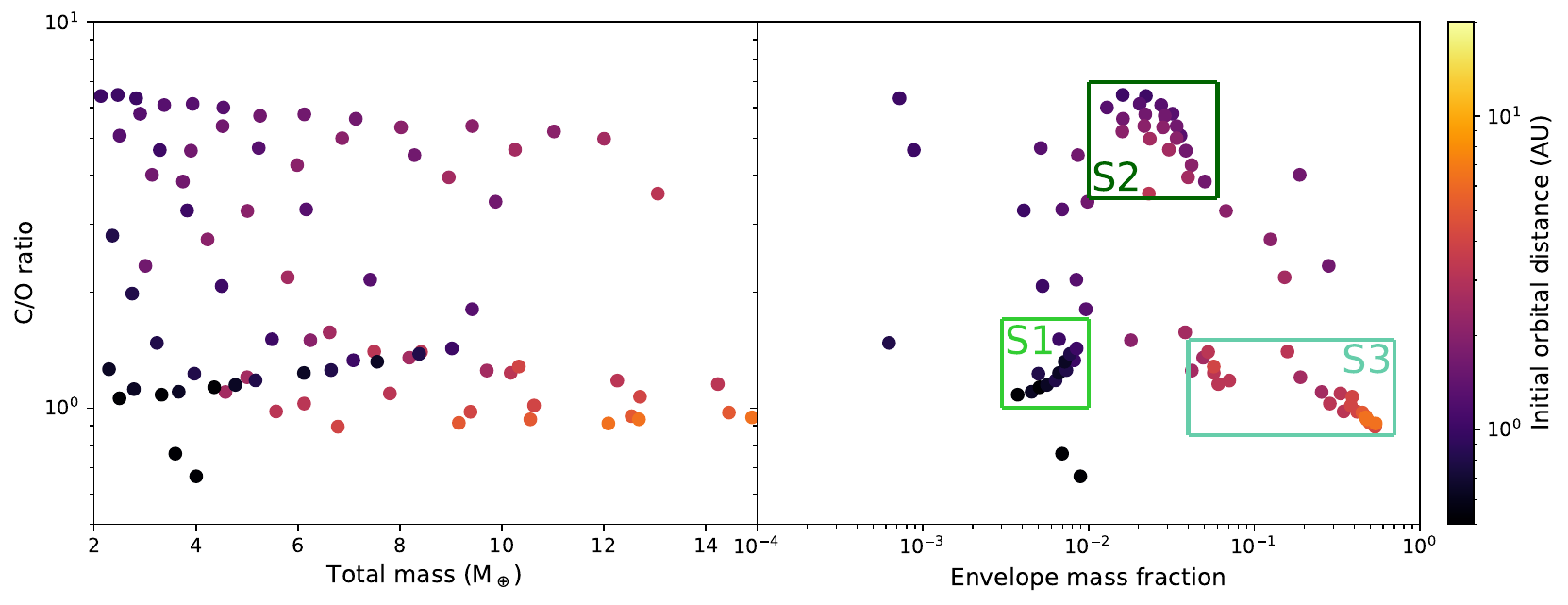}
  \caption{Same as Fig. \ref{Fig:Fig1_COratio_Mtot+Menv} but for the soot-bearing disk composition. Note that in contrast to Figure \ref{Fig:Fig1_COratio_Mtot+Menv}, the y-axis is now logarithmic and goes to clearly higher values. In the soot-bearing disks, three composition groups emerged. Group S1 consists of planets that form within the sootline, with envelope mass fractions of $3\cdot10^{-3}$ to $10^{-2}$ and C/O$_{\rm env}$ ratios of 1 to 1.7. Group S2 consists of planets that form between the sootline and water iceline, with envelope mass fractions of $10^{-2}$ to $6\cdot10^{-2}$ and C/O$_{\rm env}$ ratios of 3.5 to 7. Group S3 consists of planets that form outside of the water iceline, with envelope mass fractions of $4\cdot10^{-2}$ to $7\cdot10^{-1}$ and C/O$_{\rm env}$ ratios of 0.85 to 1.5.}
  \label{Fig:Fig4_COratio_soot}
\end{figure*}

In this section we present the differences that we find for the composition of sub-Neptunes from the different initial disk compositions and whether this can constrain disk chemistry. The initial disk composition has a significant effect on the elemental ratios in the envelopes of the formed planets. We find that with the inclusion of soot, the C/O$_{\rm env}$ ratio significantly increases. For the planets formed with the nominal disk composition a very clear separation in the C/O$_{\rm env}$ ratio could be seen based on the initial orbital distance relative to the water iceline, but for planets formed in soot-bearing disks included this distinction is less clear, as can be seen in Fig. \ref{Fig:Fig4_COratio_soot}. 

Envelope mass fractions fall into three separate groups. Group S1 coincides with group N1 for the nominal disk composition seen in Figure \ref{Fig:Fig1_COratio_Mtot+Menv}, consisting of planets with envelope mass fractions around 10$^{-2}$ that have C/O$_{\rm env}$ ratios around 1 to 1.5. Planets in group S1 formed within the water iceline and accreted most of their solid mass within the soot iceline. Because the planetesimals here consist purely of refractory species they are all accreted onto the core, the envelope composition is similar to that of the gas composition of the local disk. Group S2 consists of planets that formed mainly between the water iceline and the sootline, meaning that soot was the only solid that was accreted onto the envelope, with the gas accretion barely affecting the C/O$_{\rm env}$ ratio, due to mainly consisting of hydrogen and helium. This group of planets has envelope mass fractions between 10$^{-2}$ and 10$^{-1}$ and C/O$_{\rm env}$ ratios up to 7, the C/O ratio of the soot itself. Group S3 consists of planets that formed outside of the water iceline, accreting a wider range of volatiles and forming larger envelopes. Due to the volatiles now also containing soot, the planets that form still have C/O$_{\rm env}$ ratios significantly higher than those in group N2, with most planets in group S3 having C/O$_{\rm env}$ ratios near 1. The criteria of the different groups of planets are summarised in Table \ref{tab:Group_criteria}. Interestingly, our results are largely in line with the results of \citet{Li+2026}, showing that soot planets and soot-water worlds can also be formed when a planet formation model is used. 

In general we find that the disk composition does not significantly alter the mass or the number of sub-Neptunes that we form. This is in line with expectations since the total mass available for planet formation does not change much and the distribution of the mass between gas and solids only changes slightly at different orbital distances. We note that our model does not include all possible feedback mechanisms, in particular we assume volatile composition-independent opacities and EOSs when modelling the planet formation process.

\begin{table*}[]
\caption{Envelope mass fraction and C/O$_{\rm env}$ ratio criteria after formation for the groups of planets formed with the nominal and soot-bearing disk composition.}
\label{tab:Group_criteria}
\centering
\begin{tabular}{c|c|c|c}
Group name & f$_{\rm env}$ & C/O$_{\rm env}$ ratio &Formation location\\ \hline
N1         & $5\cdot10^{-3}-1.5\cdot10^{-2}$ & $0.7-1.5$ &Inside water iceline  \\ \hline
N2         & $5\cdot10^{-3}-5\cdot10^{-1}$ & $0.02-0.2$ &Outside water iceline \\ \hline
S1         & $3\cdot10^{-3}-10^{-2}$ & $1-1.7$ &Inside sootline \\ \hline
S2         & $10^{-2}-6\cdot10^{-2}$ & $3.5-7$ &Between sootline and water iceline \\ \hline
S3         & $4\cdot10^{-2}-7\cdot10^{-1}$ & $0.85-1.5$ &Outside water iceline   

\end{tabular}
\end{table*}

\subsubsection{C/S and N/O ratios}
While the C/O ratio has traditionally been the most discussed elemental ratio for tracing planet formation \citep{Oeberg2011_COratios}, planet formation studies have since shown that other elemental ratios can also help differentiate between different formation scenarios and even different formation mechanisms \citep{Turrini+2021,Pacetti+2022_FormationRatios,Crossfield2023}. Thanks to JWST observations such ratios have already been reported for the sub-Neptune GJ 3470 b \citep{Beatty+2024}, although most studies are restricted to reporting molecular abundances since the uncertainty of these other elemental ratios remains large when only a limited number of molecules is detected. Here we discuss the C/S$_{\rm env}$ and N/O$_{\rm env}$ ratios to show their relevance to constraining the formation history of sub-Neptunes. 

\begin{figure}
  \resizebox{\hsize}{!}{\includegraphics{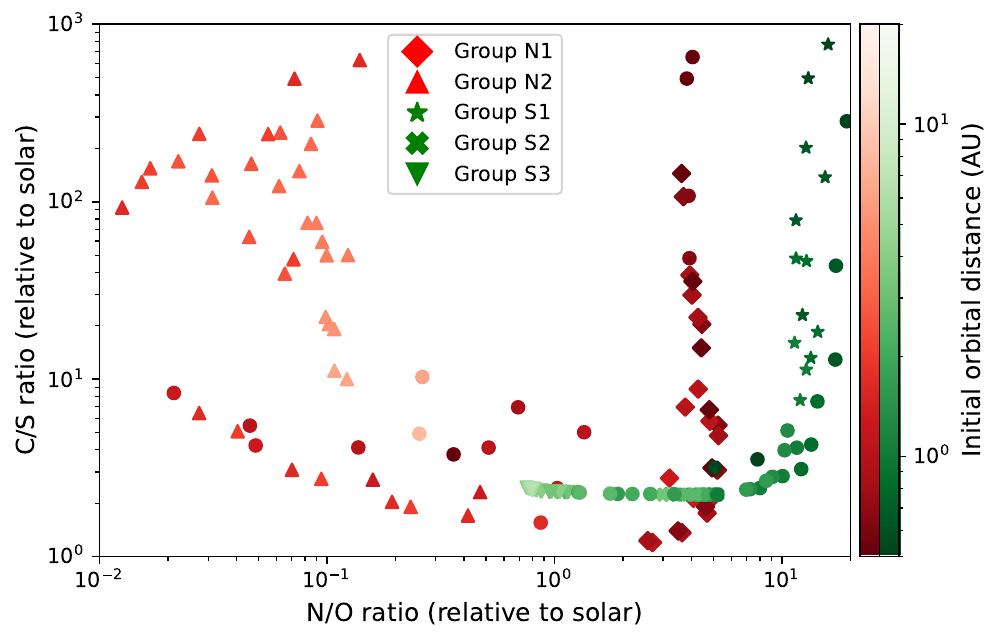}}
  \caption{Ratios of C/S$_{\rm env}$ and N/O$_{\rm env}$ relative to solar for both the nominal (red) and soot-bearing (green) disk compositions after the formation stage. The two colour bars give the initial orbital distance of the planets. The symbols indicate the groups of planets defined in Table \ref{tab:Group_criteria}.}
  \label{Fig:Fig5_CS+NOratios}
\end{figure}

In addition to C/O ratios, large differences between the different disk compositions can also be seen for other elemental ratios, that are given relative to solar ratios for clarity. The solar values are given by \citet{Magg+2022_SolarAbundances} on which the initial disk compositions are based. The values given here can be multiplied by N/O$_{\rm solar}=0.162$ and C/S$_{\rm solar}=22.4$ to obtain the actual elemental ratio. Figure \ref{Fig:Fig5_CS+NOratios} shows the C/S$_{\rm env}$ and N/O$_{\rm env}$ ratio for both planets formed with the nominal and soot disk composition and an additional figure showing the C/S$_{\rm env}$ and N/O$_{\rm env}$ ratios as a function of the C/O$_{\rm env}$ ratio can be found in Appendix \ref{Sec:AppendixForm}. For the nominal disk composition we find no clear relation between the C/S$_{\rm env}$ ratio and the formation location of sub-Neptunes, with both planets in group N1 and N2 having a wide of C/S$_{\rm env}$ ratio values. C/S$_{\rm env}$ ratios in group N1 range from 1.2 to 150 times solar and from 1.7 to 600 times solar for group N2. All sub-Neptunes have supersolar C/S$_{\rm env}$ ratios. This can be explained by 90\% of the sulfur being stored in refractory species, meaning relatively little sulfur is accreted onto the envelope. For the soot-bearing disks we find a clearer relation between the C/S$_{\rm env}$ ratio and the formation location, with planets from group S1 having a significantly higher C/S$_{\rm env}$ ratio than planets in group S2 or S3. The planets in group S2 and S3 have very similar C/S$_{\rm env}$ ratios near a value of 2, the C/S ratio of the soot itself. 

For the N/O$_{\rm env}$ ratio for the nominal disk composition, there is a very clear relation with orbital distance. Sub-Neptunes in group N1 have supersolar N/O$_{\rm env}$ ratios, with all of them having very similar values. Those in group N2 that formed farther out have subsolar N/O$_{\rm env}$ ratios, with a much larger variety in values. For the soot-bearing disks, a similar pattern is seen, with planets in group S1 having higher N/O$_{\rm env}$ ratios than those in group S2, which have a higher N/O$_{\rm env}$ ratio than those in group S3. In general the N/O$_{\rm env}$ ratios are larger than for the nominal disk composition. For the planets formed in the soot-bearing disks, the N/O$_{\rm env}$ ratios can only become slightly subsolar. The soot itself has a N/O ratio of $\sim$1.5 times solar, which puts a limit to how much the accretion of other volatiles can affect the N/O$_{\rm env}$ ratio. Using just the N/O$_{\rm env}$ or C/S$_{\rm env}$ ratio it is difficult to determine whether a sub-Neptune was formed in a disk with soot without knowing its formation history, but by combining the different elemental ratios the different disk compositions can more clearly be distinguished. 

For the H$_2$S-rich disk composition, the C/S$_{\rm env}$ ratio changes as expected, having ten times as much volatile sulfur in the disk leads to ten times lower C/S$_{\rm env}$ ratios. This suggests that if sub-Neptunes are observed with substellar C/S$_{\rm env}$ ratios there is more sulfur stored in volatile species than was found by \citet{Kama+2019_DiskSulfur} or that our assumption of refractory species being locked in the core is inaccurate. Any differences between the N/O$_{\rm env}$ ratios of planets formed with the nominal disk composition and the H$_2$S-rich disk composition are negligible.

\subsubsection{Metallicity}
\begin{figure}
  \resizebox{\hsize}{!}{\includegraphics{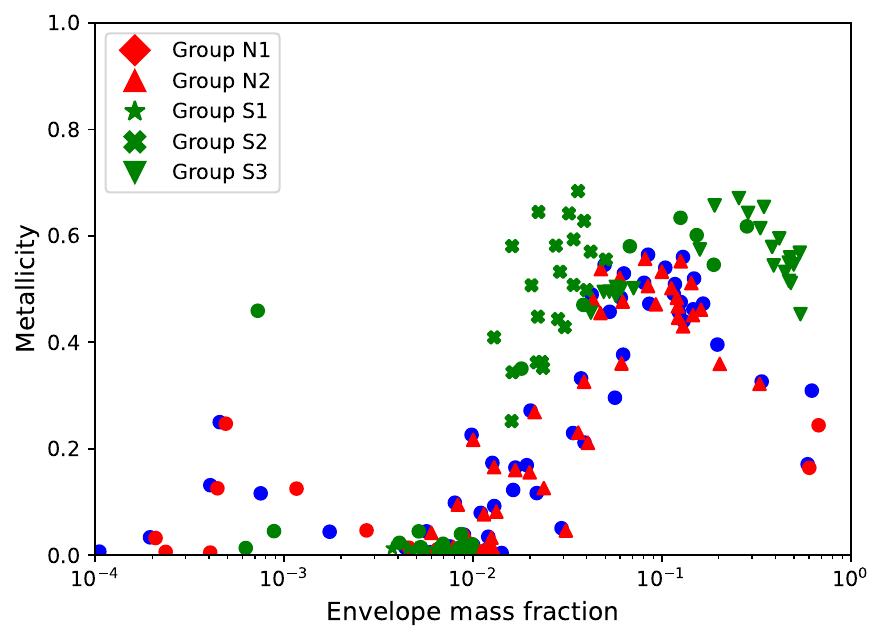}}
  \caption{Metallicity in the envelope (prior to chemical equilibration) for planets formed with our nominal (red), H$_2$S-rich (blue), and soot-bearing (green) disk composition after the formation stage. Group N1 is difficult to see since it has a very low metallicity and an envelope mass fraction of $\sim10^{-2}$, which causes it to largely be hidden behind group S1.}
  \label{Fig:Fig6_Metallicity_composition_comparison}
\end{figure}

The envelope metallicity is after the C/O ratio one
of the most important observables for understanding the
formation and evolution of planets. We define the metallicity as the mass of all the volatiles in the envelope except the hydrogen and helium gas divided by the total envelope mass. The metallicities resulting from formation prior to chemical equilibration are shown in Fig. \ref{Fig:Fig6_Metallicity_composition_comparison}. We find that overall the different disk compositions show similar relations between the envelope mass fraction and the envelope metallicity. At low envelope mass fractions (below 10$^{-2.5}$) the metallicity varies significantly, although only a small amount of formed planets have such low envelope masses. At envelope mass fractions of $\sim$10$^{-2}$, the metallicity tends to be very low, $\sim$0.005 for the nominal and H$_2$S-rich disk compositions and $\sim$0.01 for the soot disks, which primarily correspond to group N1 and S1. These sub-Neptunes have envelopes that were accreted fully within both the soot and water iceline, with the metallicities reflecting the metallicity of the local disk gas as the envelope was being accreted. At higher envelope mass fractions, the difference becomes larger, with planets in group S2 and S3 having significantly higher metallicities than planets from N2 with the same envelope mass fraction, due to accreting soot alongside the other volatile species. In general, sub-Neptunes formed with the nominal and H$_2$S-rich disk compositions have very similar metallicities. This is expected, because even in the H$_2$S-rich case, the amount of H$_2$S is small compared to the other volatile species. 

The C/O$_{\rm env}$ ratio versus metallicity after the formation stage is shown in Fig. \ref{Fig:Fig6_Metallicity_composition_comparison}. For the nominal disk composition, group N1 and group N2 can be distinguished by both the C/O$_{\rm env}$ ratio and metallicity, although distinguishing them by the C/O$_{\rm env}$ ratio might be easier than by the metallicity since some planets in group N2 have metallicities close to that of the planets in group N1. For the soot-bearing disk composition both parameters are necessary to distinguish between the three groups. Group S1 and group S3 have similar C/O$_{\rm env}$ ratios, but group S3 has much higher metallicities. Group S2 and group S3, on the other hand, have similar metallicities but differ in their C/O$_{\rm env}$ ratios.

As a caveat it should be kept in mind that the degree of envelope enrichment by dissolved impactors is subject to several assumptions. In particular it depends on the assumed size (pebbles, kilometre-sized planetesimals versus 100 km planetesimals) and properties of the impactors \citep[e.g.][]{Fortney+2013}. 

\begin{figure}
  \resizebox{\hsize}{!}{\includegraphics{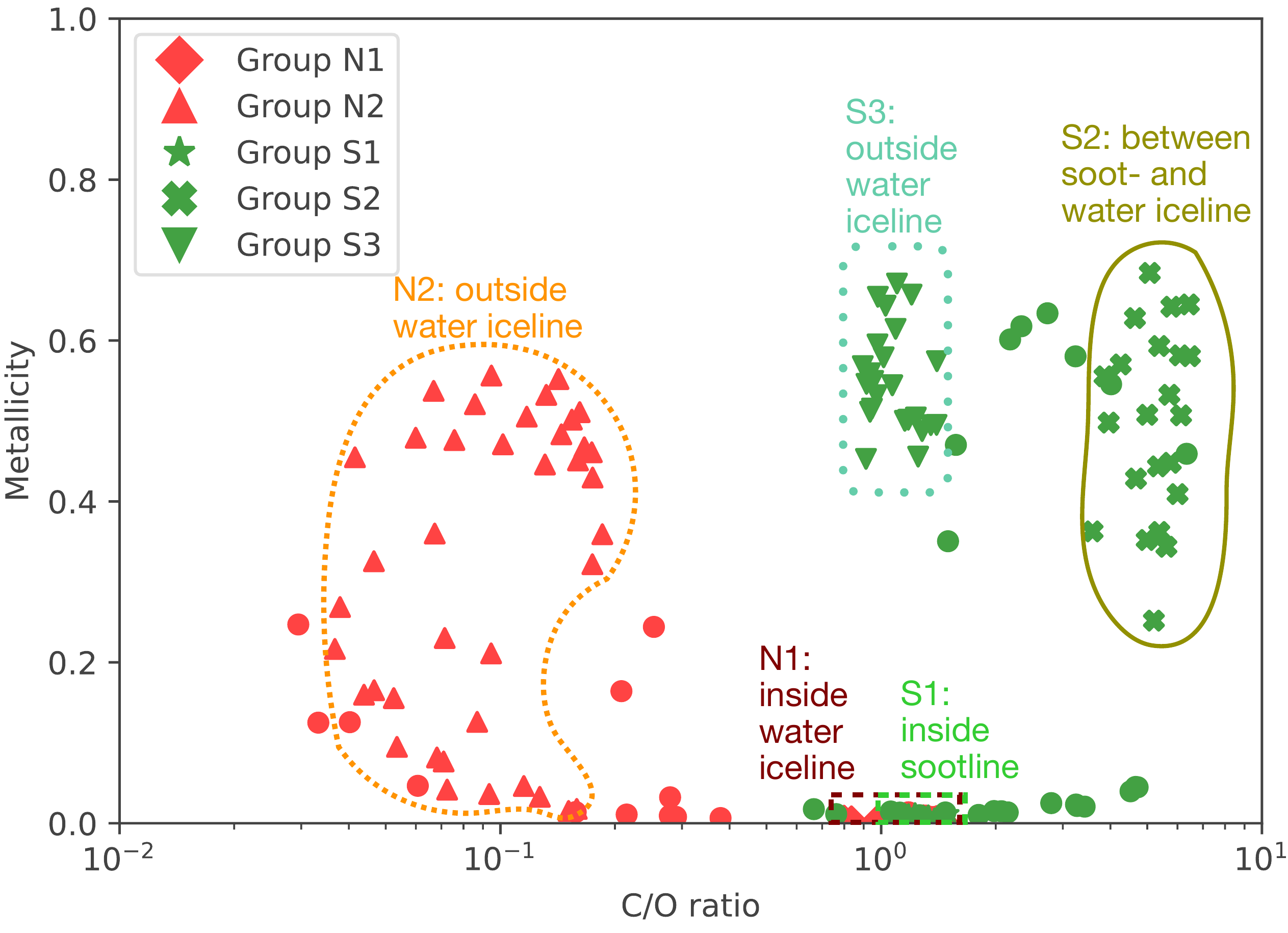}}
  \caption{Ratio of C/O versus metallicity in the envelope after the formation stage for both the nominal (red) and soot-bearing (green) disk compositions. As in Fig. \ref{Fig:Fig6_Metallicity_composition_comparison}, the group N1 is difficult to see since it has a very low metallicity and a C/O$_{\rm env}$ ratio of $\sim1$, which causes it to largely be hidden behind group S1.}
  \label{Fig:Fig15_COandZformation}
\end{figure}

\subsection{Entrapment}
\begin{figure}
  \resizebox{\hsize}{!}{\includegraphics{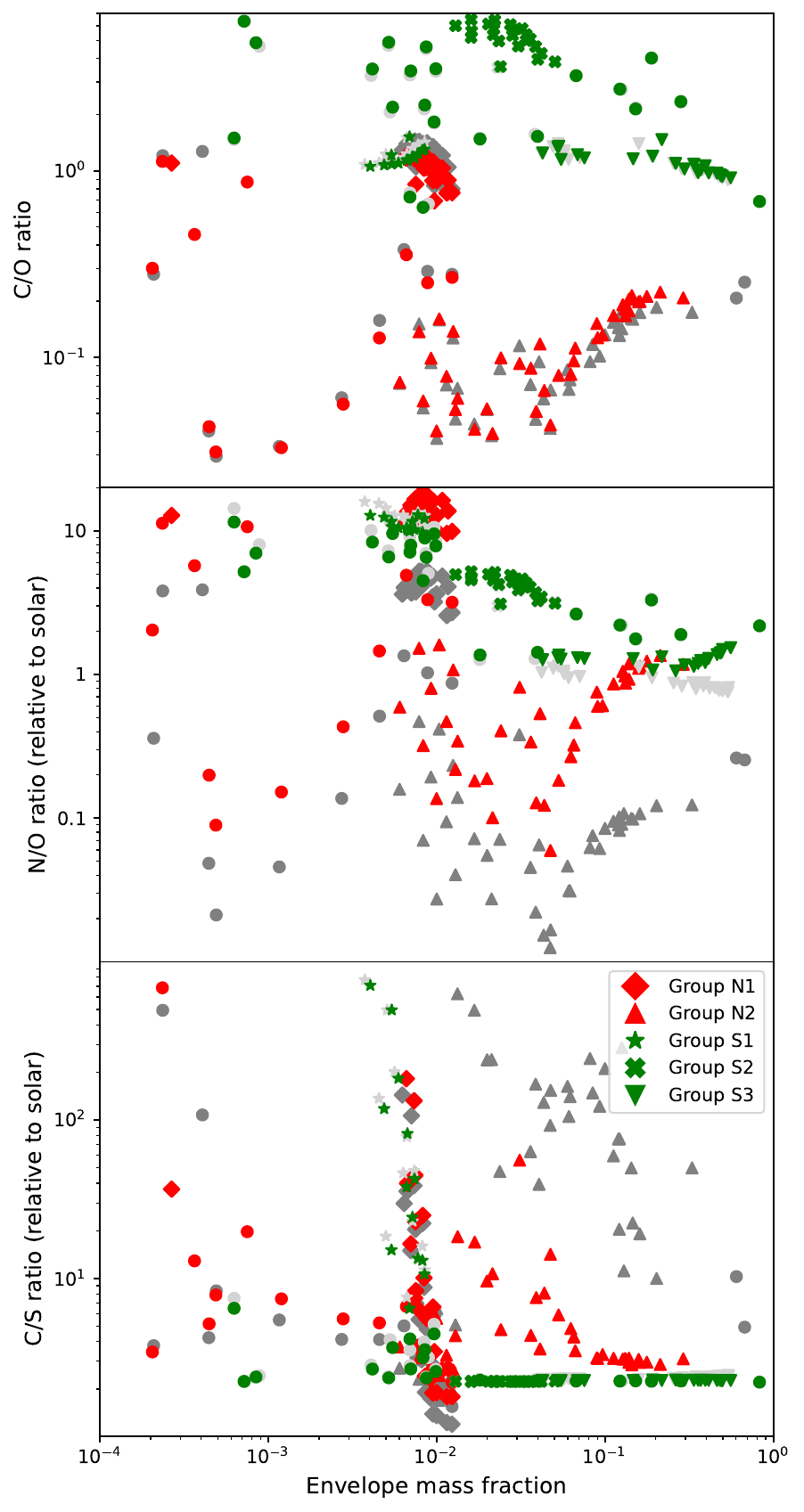}}
  \caption{Ratios of C/O$_{\rm env}$, N/O$_{\rm env}$, and C/S$_{\rm env}$ relative to solar for planets formed with both the nominal (red) and soot (green) disk composition after the formation stage (so prior to equilibration) with entrapment included. The elemental ratios for the case without entrapment are shown in grey and light grey for the nominal and soot disks, respectively.}
  \label{Fig:Fig7_CO+NOratios_entrapment}
\end{figure}

In this section we present the results of the models with entrapment and compare them to the previous results. Entrapment does not affect the final planet mass, in line with what we find for the different disk compositions. The different models have different distributions of refractory, volatile, and gas species throughout the disk, but this does not meaningfully alter the material available to form planets. Differences can be observed in the elemental ratios in the envelopes of the planets, although the differences are less severe than found for the different disk compositions. The C/O$_{\rm env}$, N/O$_{\rm env}$, and C/S$_{\rm env}$ ratios for the nominal and soot disks with and without entrapment are shown in Fig. \ref{Fig:Fig7_CO+NOratios_entrapment}. For the nominal disks entrapment leads to slightly lower C/O$_{\rm env}$ ratios for the planets in group N1. In the inner disk the gas C/O$_{\rm env}$ ratio is lower by the time these planets accrete their envelopes since the entrapped species combined have a lower C/O ratio than the gas, thus lowering the C/O$_{\rm env}$ ratio as they are released. This is also related to their presence in the gas phase exceeding that of water due to the irreversible nature of the release from the ice matrix. The planets in group N2 have higher C/O$_{\rm env}$ ratios when entrapment is included. These planets accrete a lot of water ice, which is why they have lower C/O$_{\rm env}$ ratios than the planets in group N1. The inclusion of entrapment leads to an increase in C/O$_{\rm env}$ ratio for these planets, because the C/O ratio of the entrapped species is larger than what their C/O$_{\rm env}$ ratio would be without entrapment. The overall effect of this is that the groups of planets are brought closer together in C/O$_{\rm env}$ ratio when entrapment is included, although they can still clearly be distinguished. For the disk composition with soot, the effect of entrapment on the C/O$_{\rm env}$ ratio is smaller. For planets in group S1, we find a small decrease in C/O$_{\rm env}$ ratio when entrapment is included. This is for the same reason as for group N1, although the overall effect is smaller. For planets in groups S2 and S3, the effect of entrapment on the C/O$_{\rm env}$ ratio is very small, due to these planets having a significant amount of carbon and oxygen from soot in their envelopes.

The effect of entrapment on the N/O$_{\rm env}$ ratio is significantly stronger. For the nominal disk composition, the inclusion of entrapment leads to a strong increase in the N/O$_{\rm env}$ ratio for all sub-Neptunes. This is due to the entrapment of N$_2$ in H$_2$O ice, which guarantees that N$_2$ is accreted with the accretion of H$_2$O ice, but also that the amount of N$_2$ gas in the inner disk increases early on in the disk lifetime, because of pebbles containing H$_2$O ice and entrapped N$_2$ drifting across the water iceline. On average the N/O ratios of sub-Neptunes with entrapment are $\sim$3 times higher than without entrapment. For the soot disks, the N/O$_{\rm env}$ ratio decreases slightly when including entrapment for planets in group S1, which have a large N/O$_{\rm env}$ ratio without entrapment. These planets accrete their envelope at a late stage, from the locally available gas, with entrapment limiting the amount of N$_2$ in the gas. These planets can have an N/O$_{\rm env}$ ratio of up to $\sim$20\% lower. For planets in group S3, entrapment leads to an increase in the N/O$_{\rm env}$ ratio, because these planets accrete a significant amount of H$_2$O ice. Since the entrapped species together have a larger N/O ratio than these planets would have without entrapment, this leads to an increase in the N/O$_{\rm env}$ ratio. For planets in group S2, the effect of entrapment on the N/O$_{\rm env}$ ratio is very small since their N/O$_{\rm env}$ ratios is overwhelmingly determined by the N/O ratio of the soot they accrete, which is not affected by entrapment.

The effect of entrapment on the C/S$_{\rm env}$ ratio for planets formed with the nominal disk composition is surprisingly large. The entrapment of H$_2$S in H$_2$O ice greatly reduces the variance in the C/S$_{\rm env}$ ratio. Planets in group N1, which formed within the water iceline tend to accrete slightly less H$_2$S when entrapment is included, while planets in group N2 accrete more H$_2$S when entrapment is included. The entrapment of carbon species only has a small effect on the C/S$_{\rm env}$ ratio. The effect is similar for the H$_2$S-rich disk composition since the increased abundance of H$_2$S scales by the same ratio, independent of whether the H$_2$S is entrapped. For the soot disks the effect of entrapment on the C/S$_{\rm env}$ ratio is much smaller, due to the soot already containing a significant amount of sulfur. 

\section{Results: Composition after chemical equilibration}\label{Sec:Results_chem_eq}
Combining the imprint of formation onto composition as discussed in the previous section with the consequences of chemical equilibration is a major aspect of this paper. In this section we examine the effect of chemical equilibration, focusing on the resulting envelope composition which might be accessible to present-day atmospheric observations. We use the same groups of planets indicated in Table \ref{tab:Group_criteria} in our analysis, but it is important to note that the criteria for the groups are only applied after formation. This means that the members of each group are the same after chemical equilibration, even though their C/O$_{\rm env}$ ratio or envelope mass might change. 

\subsection{Modification of the C/O ratio}
Figure \ref{Fig:Fig8_COratio_after} shows how equilibration changes the C/O$_{\rm env}$ ratio for both the nominal and soot-bearing disk compositions. We find that chemical equilibration in general tends to lead to lower C/O$_{\rm env}$ ratios, but the magnitude of this change depends on the planet. Equilibration only moderately affects the amount of carbon in the envelope, with the decreased abundance of carbon being limited to a few percent, only having a small effect on the C/O$_{\rm env}$ ratio. This is because carbon-bearing gas species (CO, CO$_2$ and CH$_4$) have low solubilities compared to other gaseous species, thereby limiting the amount of carbon that can be dissolved in the mantle. Therefore, changes in the C/O$_{\rm env}$ ratio are dominantly governed by the redistribution of oxygen between the envelope, mantle, and metallic core.

\subsubsection{Nominal disk composition}
The planets in group N1 that had a larger C/O$_{\rm env}$ ratio after formation end up with very low C/O$_{\rm env}$ ratios after equilibration. These planets, which formed within the water iceline, had small envelope masses and low metallicities after formation and are therefore strongly affected by oxygen being redistributed from the mantle to the envelope during equilibration. Simply speaking, from formation an oxygen-poor reducing hydrogen atmosphere above an oxygen-rich (from the silicates) mantle results. Following equilibration oxygen in the mantle is extracted and added to the envelope. Since the mass of the mantle far exceeds that of the envelope ($\sim$1~\%), the oxygen budget overwhelms those of H, C, and N in the envelope to produce O-rich gas species (see section \ref{Sec:Discussion}).

The group of planets that formed outside of the water iceline, group N2, have larger envelope masses and higher metallicities. Therefore, their envelope compositions are less affected by the redistribution of oxygen and as a result has larger C/O$_{\rm env}$ ratios than group N1 after equilibration, even though their C/O$_{\rm env}$ ratio is also low ($<$0.1). Put again simply, these planets start from formation closer to the equilibrium state, because the accretion of ices already added oxygen into their hydrogen envelopes. Despite oxygen redistribution from the mantle into the envelope by chemical equilibration, the decrease in the C/O$_{\rm env}$ ratio relative to its pre-equilibrated state is modest, typically $\sim$25 \%.  

These results are in line with the findings of \citet{Werlen+2025_COratiosubnep} that sub-Neptunes with larger atmosphere masses have larger C/O$_{\rm env}$ ratios after equilibration than sub-Neptunes with smaller atmospheric masses. However, our results differ from their conclusion that the C/O$_{\rm env}$ ratio is not inherited from the formation stage at all since planets that formed outside of the water iceline tend to retain their C/O$_{\rm env}$ ratio during equilibration. In that regard our results are more in line with those of \citet{Werlen+2026}, who also use data from the Generation 3 Bern planet formation model \citep{Emsenhuber+2021_NGPPS1}, although they use compositions from a static snapshot of the young, hot protoplanetary disk with the assumption of all carbon partitioning to ices. They find a clear relation between the formation location and C/O ratio after equilibration. However, we find that the C/O$_{\rm env}$ ratio decreases due to equilibration, whereas they find that equilibration on average leads to an increase in C/O$_{\rm env}$ ratio, owing to their assumption that C is able to partition perfectly between atmosphere, core, and mantle. However, the degree to which this assumption is valid depends upon the timing of C delivery during accretion, as well as the partition coefficients between core and mantle at extreme pressure and temperatures, which are highly uncertain \citep{blanchard2022,fischer2020}. We find that formation and chemical equilibration both matter in setting the final composition. 

\subsubsection{Soot-bearing disk composition}
For the soot-bearing disk composition, the oxygen abundance in the envelope  can increase or decrease  during equilibration. Planets in group S1 are driven to lower C/O$_{\rm env}$ ratios through equilibration as per the planets in group N1, although less extreme. For planets in group S2, which have large C/O$_{\rm env}$ ratios after formation, equilibration can lead to either an increase or decrease of the C/O$_{\rm env}$ ratio, with the overall change being relatively small. Planets in group S3 tend to lose some of the oxygen in the envelope to the mantle during equilibration, increasing the C/O$_{\rm env}$ ratio. After equilibration it is significantly harder to differentiate the last two groups based on the C/O$_{\rm env}$ ratio, because the C/O$_{\rm env}$ ratios of these two groups cover a similar range after equilibration. 

\begin{figure}
  \resizebox{\hsize}{!}{\includegraphics{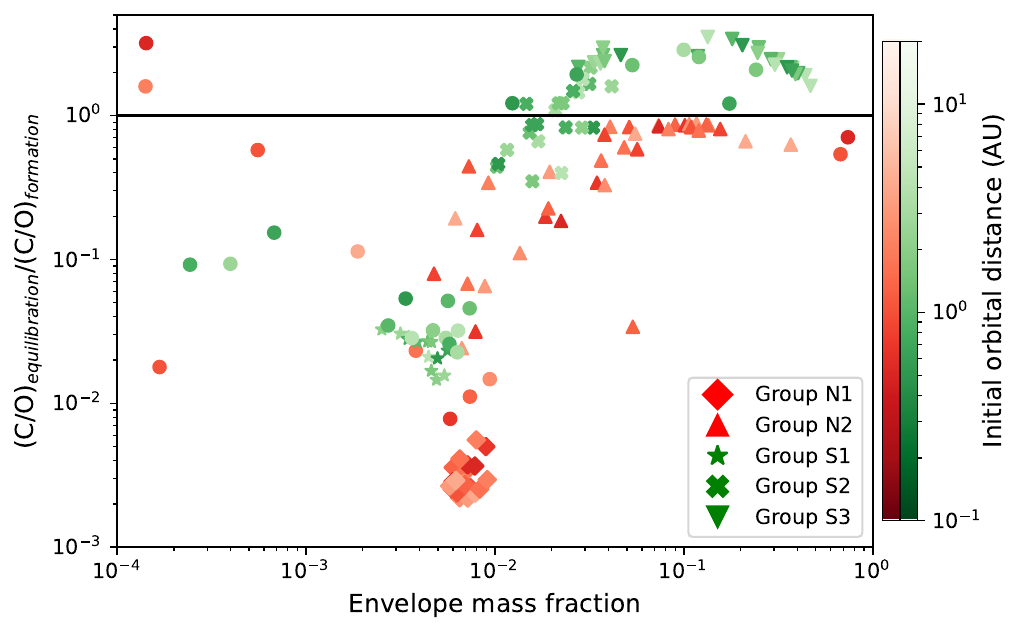}}
  \caption{Ratio of C/O$_{\rm env}$ after equilibration relative to the C/O$_{\rm env}$ ratio after formation for both the nominal (red) and soot-bearing (green) disk compositions.}
  \label{Fig:Fig8_COratio_after}
\end{figure}

Since nitrogen and sulfur accreted into the envelope remain there during equilibration in our model, any changes in elemental ratios that involve nitrogen or sulfur is governed entirely by the change in the abundance of the other element. For example, changes to the C/S$_{\rm env}$ ratio are minimal since only a small fraction of carbon can be dissolved in the mantle, while the N/O$_{\rm env}$ ratio can change drastically during equilibration, because of how oxygen is partitioned. Even though the dissolution of carbon is limited, the dissolution of hydrogen is substantial, affecting the metallicity of the envelope. 

\subsection{Metallicity and C/O after equilibration}
\begin{figure}
  \resizebox{\hsize}{!}{\includegraphics{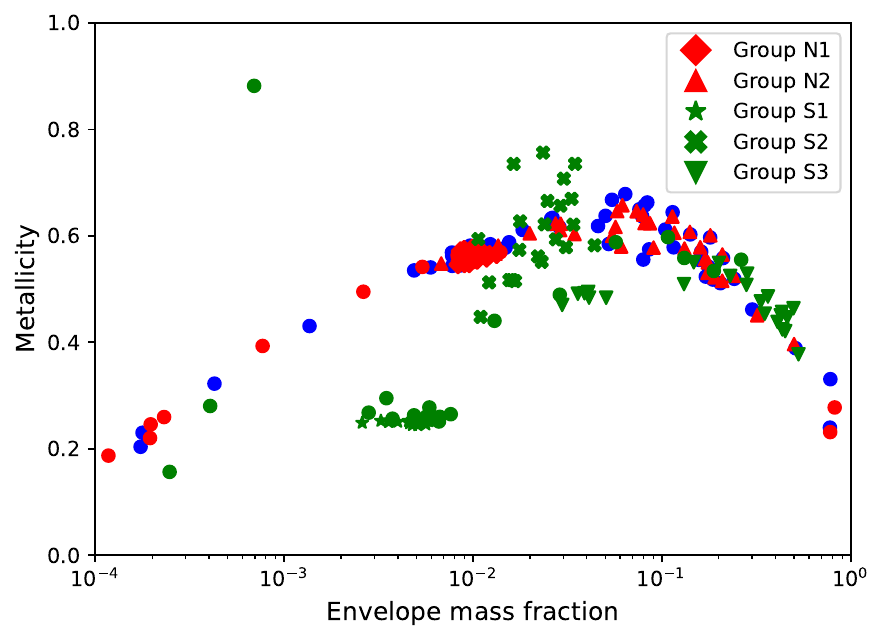}}
  \caption{Same as Fig. \ref{Fig:Fig6_Metallicity_composition_comparison}, but for the envelope mass fraction and envelope metallicity after chemical equilibration for planets formed with the nominal (red), H2S-rich (blue), and soot-bearing disk compositions (red).}
  \label{Fig:Fig9_bm_Metallicities}
\end{figure}

The metallicity after equilibration is shown in Fig. \ref{Fig:Fig9_bm_Metallicities}. After chemical equilibration the sub-Neptunes formed with the nominal disk composition still have metallicities similar to those planets formed in H$_2$S-rich disks, which was also the case for the metallicity post-formation. Comparing the metallicities prior and post equilibration, in general we find that planets with lower envelope mass fractions and low metallicities obtain significantly higher metallicities (up to $\sim$0.55) than after formation, though they are still amongst the lowest in the population of planets studied. Planets with intermediate envelope mass fractions near $\sim$0.05 have the highest post-equilibration metallicities ($\sim$0.75). However, those in with the highest envelope mass fractions define a trend of declining metallicities. For the nominal disk composition, for Group N1 (planets forming inside of the water iceline), which have low envelope mass fractions of about 0.01, the metallicity increases significantly from about 0.01 to 0.6. For Group N2 (planets forming outside of the water iceline) with intermediate envelope mass fraction of about 0.1, the metallicity increases to about 0.6. For the soot-bearing disk composition the effect of chemical equilibration is slightly different. The metallicity of planets in group S1 only increases to about 0.25. Planets in group S2 experience a slight increase in metallicity, similar to planets in group N2, while the metallicity of planets in group in S3 decreases from about 0.6 to 0.5. Overall equilibration leads to the metallicity being governed largely by the envelope mass fraction, even though differences between the disk compositions and even within the groups are still present. The increase in metallicity can in part be explained by hydrogen and helium dissolution in the mantle, which is more efficient for the nominal disk composition. The outgassing of oxygen also leads to an increase in the envelope metallicity. We discuss how the outgassing of oxygen differs between the two disk composition by analysing the oxygen partitioning in Sect. \ref{sec:OxygenPart}. 

\begin{figure}
  \resizebox{\hsize}{!}{\includegraphics{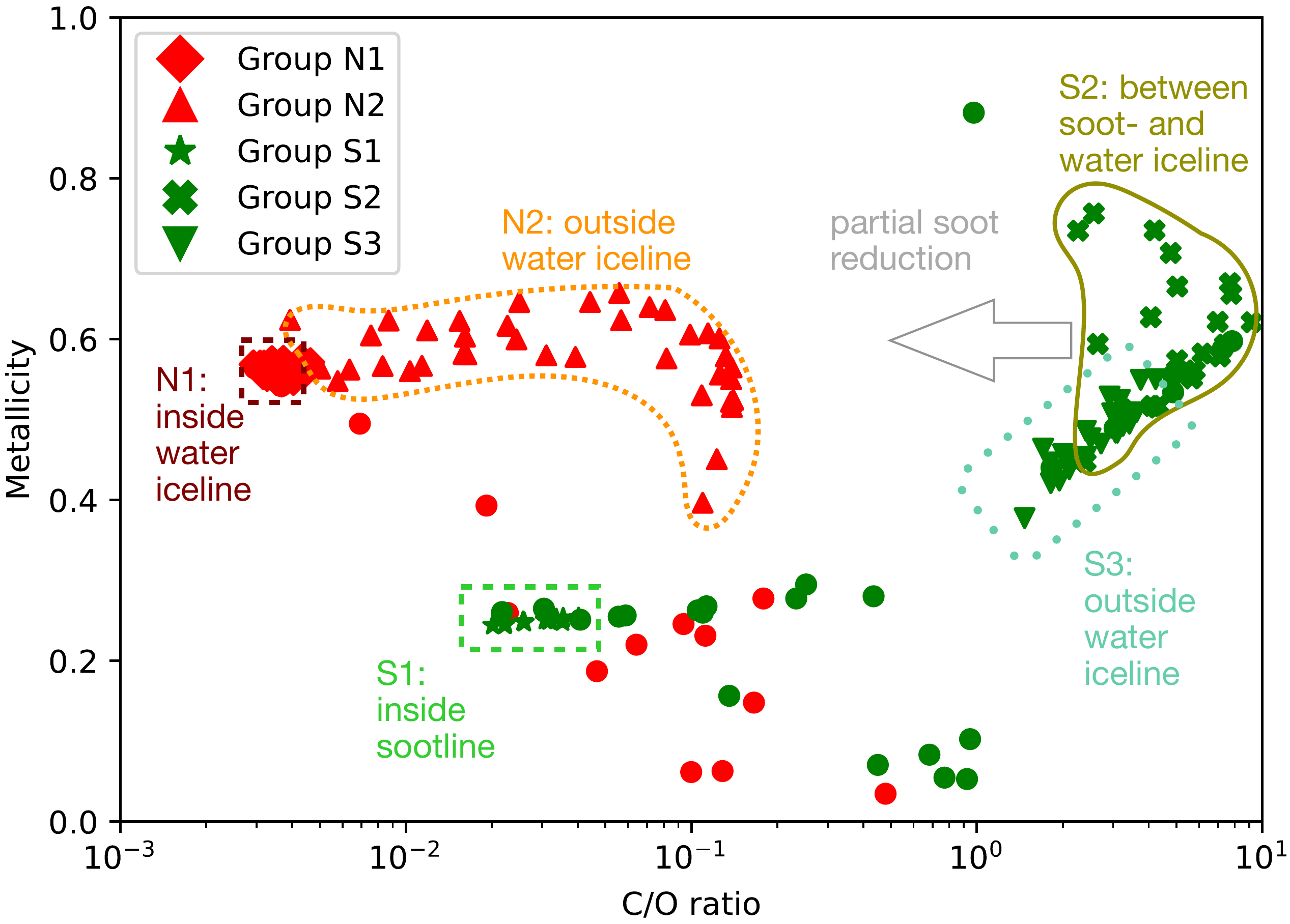}}
  \caption{Ratio of C/O versus metallicity in the envelope after equilibration for both the nominal (red) and soot-bearing (green) disk compositions. The five groups of formation location are indicated in the plot. While equilibration significantly modifies the composition of sub-Neptunes relative to post-formation, at least for some groups, the imprint of formation (i.e. the formation location relative to icelines) still remains visible and distinguishable in the two-dimensional C/O - metallicity plane. }
  \label{Fig:Fig14_COvsMetallicity}
\end{figure}

The C/O$_{\rm env}$ ratio versus metallicity after equilibration is shown in Fig. \ref{Fig:Fig14_COvsMetallicity}. While the two groups N1 and N2 for the nominal disk composition cannot be distinguished based on metallicity only after equilibration for many cases (in contrast to prior to it), combining it with the C/O$_{\rm env}$ shows that the two groups are still distinct for the large majority of planets. \citet{Steinmeyer+2026} find a lower final values for the C/O$_{\rm env}$ ratio and metallicity of about 10$^{-5}$ and 0.1 respectively for their standard case for a sub-Neptune formed within the water iceline. They find a wider range of C/O$_{\rm env}$ ratios of 10$^{-6}$ to 0.3 when varying their parameters. For planets formed outside of the water iceline, they find a C/O$_{\rm env}$ ratio of 10$^{-1}$ and metallicity of 0.68 for their standard case, with the C/O$_{\rm env}$ ratio ranging from 10$^{-5}$ to 10$^{1}$ when varying the parameters. In general they find a much wider range of values of C/O$_{\rm env}$ ratios for both groups. This can be explained by their model allowing partitioning of carbon into the metallic phase. They also used values of f$_{\rm H_2O}$ and f$_{\rm H_2}$ that cover a wider range of values than we find from formation, which leads to a larger spread in C/O$_{\rm env}$ values. It could also be in part the result of them varying the chemical equilibration parameters as well, which we do not do. For the soot-bearing disk composition, we find that both the C/O$_{\rm env}$ ratio and metallicity are necessary to properly distinguish the three groups. Group S1 can best be separated from the other two groups based on the C/O$_{\rm env}$ ratio, while the C/O$_{\rm env}$ ratio does not suffice to distinguish between group S2 and S3. Planets in group 3 tend to have lower metallicities than planets in group S2, although there is some overlap. This is a key result of our study: while chemical equilibration does (in some cases significantly, in others mildly) modify the composition of sub-Neptunes, the imprint of formation still remains, which should make it possible to trace back the formation location relative to icelines. 

\begin{figure*} 
\centering
   \includegraphics[width=17cm]{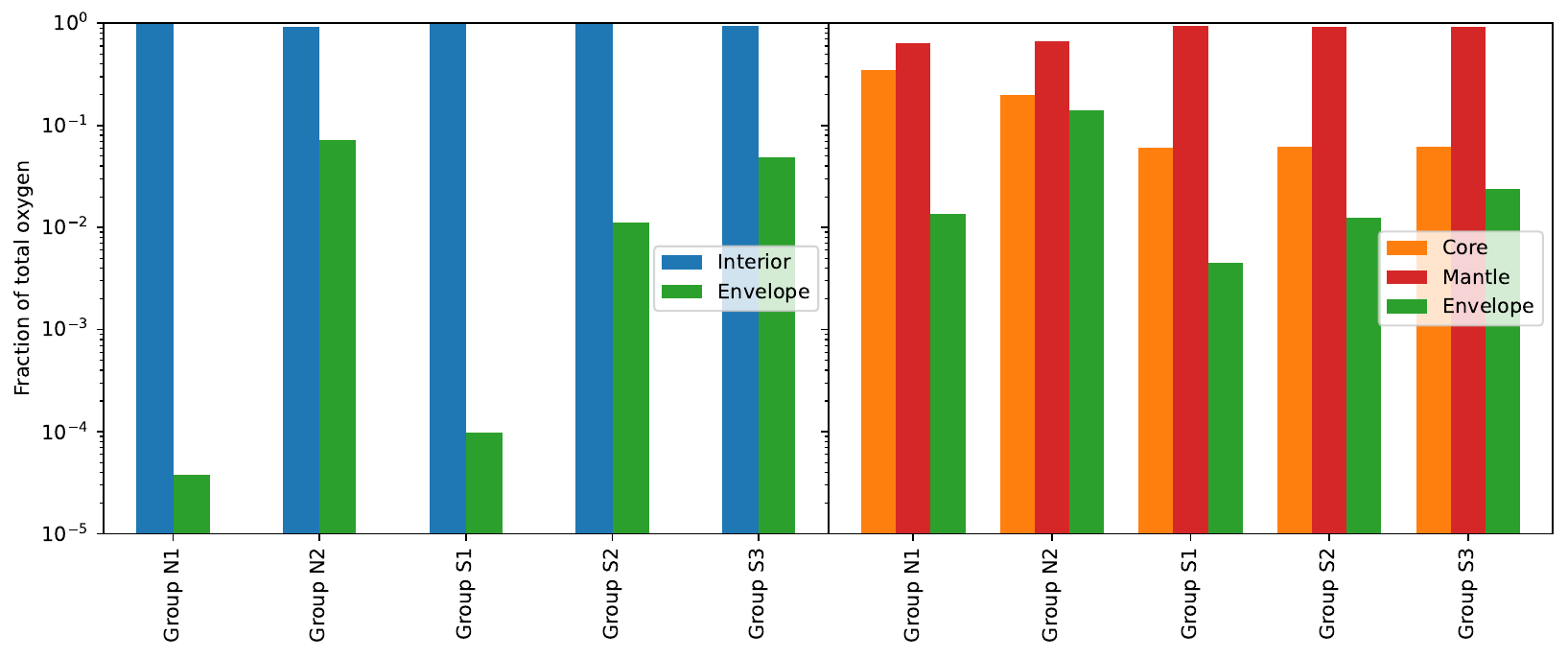}
     \caption{Fraction of oxygen in the interior and envelope after formation (left) and the partitioning of oxygen between the core, mantle, and envelope after chemical equilibration for the groups of sub-Neptunes indicated in Figs. \ref{Fig:Fig1_COratio_Mtot+Menv} and \ref{Fig:Fig4_COratio_soot}.}
     \label{Fig:Fig12_oxygen_distribution}
\end{figure*}

For the nominal disk composition, we do not find a relation between the envelope metallicity and the C/O$_{\rm env}$ ratio. For the soot-bearing disk composition, we find a positive relation between the envelope metallicity and the C/O$_{\rm env}$ ratio. Our results disagree with \citet{Seo+2024}, who found a negative relation between O/H and C/O after equilibration. Chemical equilibration also significantly lowers the spread in metallicity at a given envelope mass fraction, although this effect is not as strong for the soot disks because these sub-Neptunes contain significantly more carbon and nitrogen in their envelopes after formation, with carbon barely dissolving in the mantle and nitrogen not dissolving at all, meaning that any variety in the envelope abundances of these elements after the formation-stage is retained after equilibration. Our soot-bearing disk composition is probably an end member case, as it neglects any potential mechanism that could destroy or at least reduce its abundance in the disk, such as photolysis \citep{Anderson+2017,Vaikundaraman+2025} or heating in the inner disk around young stars \citep{VantHoff+2020}. Another possibility is that protoplanetary disks contain a combination of soot and amorphous carbon. In either case it is therefore very well possible that partial soot reduction would shift the points along the grey arrow indicated in Fig. \ref{Fig:Fig14_COvsMetallicity}, moving planets in group S2 closer to those in group N1. This would lead to planets with C/O$_{\rm env}$ ratios closer to the solar value. 

\subsection{Partitioning of oxygen} \label{sec:OxygenPart}
Even though the atmospheric elemental abundances of individual planets can vary greatly, both after formation and after equilibration, patterns can be more clearly distinguished when analysing groups of planets as a whole. Since oxygen is the only element that is partitioned between the gaseous, metallic, and silicate phases, we examined oxygen partitioning for the different groups, as this can help elucidate the changes in C/O$_{\rm env}$ ratio and metallicity. Figure \ref{Fig:Fig12_oxygen_distribution} shows the distribution of oxygen before and after equilibration for the different groups, where it is important to note that the formation model the core and mantle are combined as the interior. 

For all groups the majority of oxygen is stored in the mantle after equilibration, followed by the core and the envelope on average for each of the groups. The core contains a larger fraction of oxygen for planets formed with the nominal disk composition compared to planets formed in soot-bearing disks after equilibration. This can be explained by the fact that the fraction of oxygen relative to the total mass of the planets formed with the nominal disk composition is significantly higher than those formed in soot disks, which suggests that the fraction of oxygen stored in the core is higher because the mantle has become saturated. The oxygen fraction in the envelope is also larger for planets formed with the nominal disk composition compared to planets formed with the soot-bearing disk composition. This explains why the metallicity of group S1 is significantly lower than that of group N1 after equilibration. It also explains how equilibration leads to a decrease in metallicity for group S3 since it actually has a lower fraction of oxygen in the envelope after equilibration compared to after the formation stage. The fraction of oxygen in the envelope does not change for group S2, with the metallicity increase coming purely from hydrogen and helium dissolving in the mantle.

\subsection{Changes in the Z$_{\rm env}$-C/O$_{\rm env}$ plane}
\begin{figure}
  \resizebox{\hsize}{!}{\includegraphics{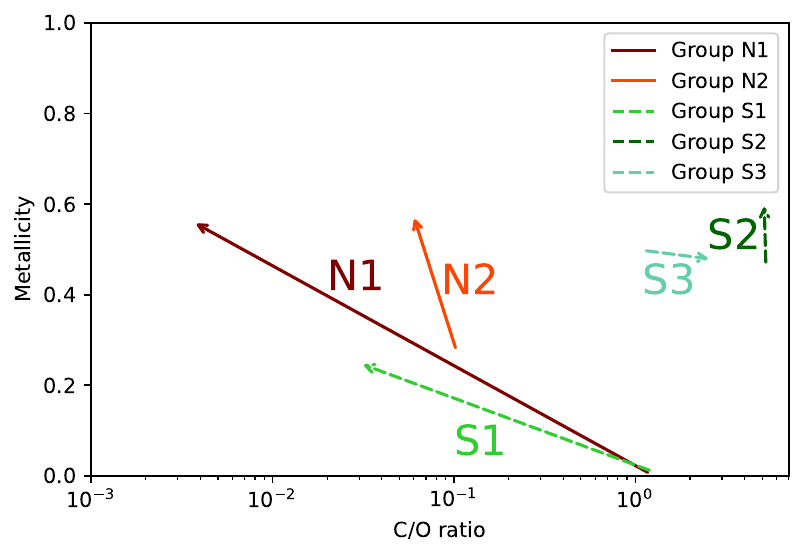}}
  \caption{Change in C/O$_{\rm env}$ ratio and envelope metallicity of the groups of sub-Neptunes indicated in Figs. \ref{Fig:Fig1_COratio_Mtot+Menv} and \ref{Fig:Fig4_COratio_soot} caused by chemical equilibration. The starting points of the arrows indicate representative values resulting from formation prior to equilibration, while the end point indicates the values after it. If equilibration is only partial, planets would be found along the arrows. It should be noted that there is significant spread in the actual values for most groups. (Fig. \ref{Fig:Fig15_COandZformation} and \ref{Fig:Fig14_COvsMetallicity}).}
  \label{Fig:Fig11_COandZchange}
\end{figure}

The change in C/O$_{\rm env}$ ratio and envelope metallicity for the groups of planets are shown in Fig. \ref{Fig:Fig11_COandZchange}. The group of planets formed inside of all icelines (Group N1 and S1) has similar C/O ratios after formation for both disk compositions, and the effect of equilibration is also similar for both groups, although the increase in metallicity and decrease in C/O$_{\rm env}$ ratio are smaller for S1 than for N1, which is in line with the results of Figs. \ref{Fig:Fig8_COratio_after} and \ref{Fig:Fig9_bm_Metallicities}. The substantial decrease in C/O$_{\rm env}$ ratio reflects the lack of H accreted, meaning the mantle imposes relatively oxidising conditions on the envelope Fig.\ref{Fig:Fig12_oxygen_distribution}. Group N2 undergoes a smaller change during equilibration, only leading to a small decrease in the C/O$_{\rm env}$ ratio and a small increase in the metallicity. 

For the soot-bearing disks, the second group of sub-Neptunes S2, those formed between the sootline and the water iceline, there is a small increase in the metallicity while the C/O$_{\rm env}$ ratio does not change for the group as a whole, with the decreases and increases in C/O$_{\rm env}$ ratio observed for individual planets in Fig. \ref{Fig:Fig8_COratio_after} balancing out. Group S3 experiences an increase in C/O$_{\rm env}$ ratio and a very small decrease in envelope metallicity during equilibration. This is also in line with the effects on the C/O$_{\rm env}$ ratio  and the negative correlation between the metallicity and envelope mass fraction observed earlier. 

The arrows in \ref{Fig:Fig11_COandZchange} can also be interpreted as the tracks along which atmospheric compositions should evolve from their formation-state if chemical equilibration would only be partial and full as assumed in our model. A potential reason could for example be convective inhibition \citep{Modirrousta-Galian+2025}. The length of the arrow is inversely correlated with the accreted, and the direction with the relative oxidation state of the accreted matter.

\begin{figure}
  \resizebox{\hsize}{!}{\includegraphics{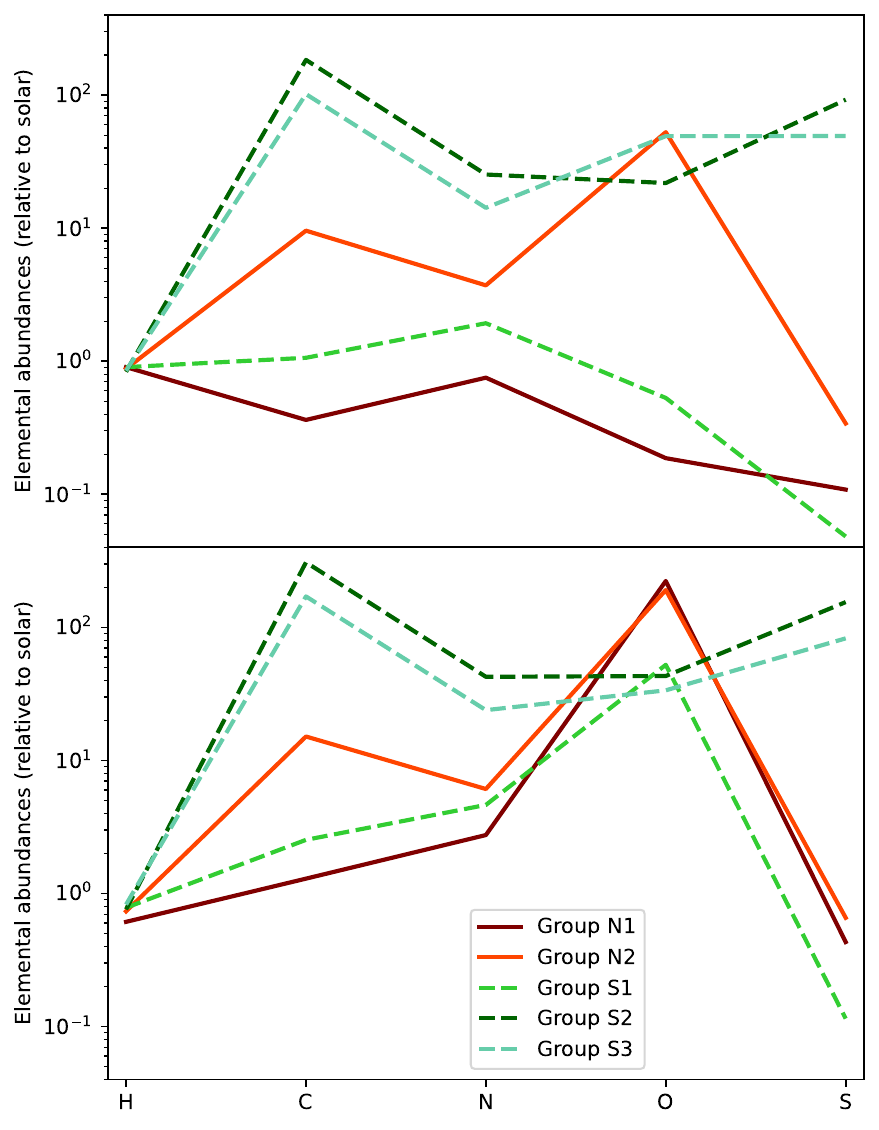}}
  \caption{Envelope abundance of the most important volatile elements after formation (top) and after equilibration (bottom) for the groups of sub-Neptunes indicated in Figs. \ref{Fig:Fig1_COratio_Mtot+Menv} and \ref{Fig:Fig4_COratio_soot}.}
  \label{Fig:Fig13_elemental_abundances}
\end{figure}

The envelope abundances of the most important volatile elements is shown in Fig. \ref{Fig:Fig13_elemental_abundances} based on the groups of planets described previously. Since most elements have been discussed already, we only highlight some interesting results. The hydrogen abundance is close to solar for all groups both before and after equilibration with very little differences between, simply because none of the groups have metal abundances -- by number -- high enough to significantly alter the hydrogen abundance. The hydrogen abundance is lowest for group N1 and N2, for which hydrogen dissolution is most efficient, although this not the case for helium dissolution. The change in the nitrogen and sulfur abundance is small for all groups since they remain in the envelope during equilibration, with any change in the abundance following from a change in the envelope mass. For both planets formed with the nominal disk composition and planets formed in soot disks, group 1 has a low carbon and oxygen abundance before equilibration. Both the carbon and oxygen abundance increase during equilibration, although the increase is significantly stronger for oxygen. Additional elemental ratios for individual planets can be found in Appendix \ref{Sec:AppendixEqui}. The core composition of the different groups, as well as the oxygen fugacity and gas pressures of different species can be found in Appendix \ref{App:ExtraEquilibration}.

\section{Discussion} \label{Sec:Discussion}
\subsection{Water and methane mixing ratios and comparison with observations}
To assess whether these different compositional groups of planets could be discerned via present-day atmospheric observations, and whether the results of our model line up with observed sub-Neptunes, we calculated the abundance of atmospheric species at equilibrium. We performed these calculations at a temperature of 300 K and a pressure of 1 mbar based on the elemental abundances determined by the chemical equilibration model using \textsc{fastchem cond} \citep{Kitzmann+2024_FastchemCond}. 

\begin{figure}
  \resizebox{\hsize}{!}{\includegraphics{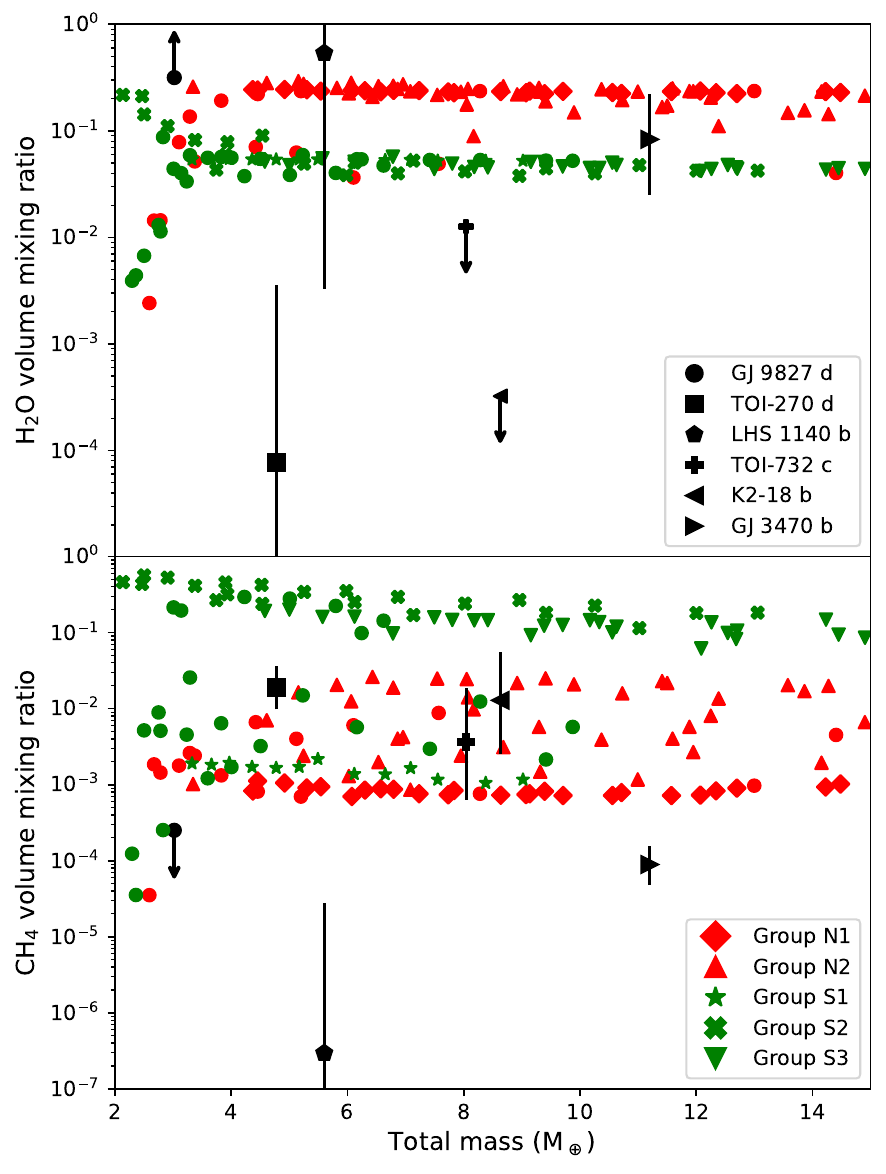}}
  \caption{Volume mixing ratio of H$_2$O and CH$_4$ at equilibrium including condensation for both the nominal (red) and soot-bearing (green) disk compositions at 1 mbar and 300 K based on the envelope elemental abundances after chemical equilibration. The H$_2$O and CH$_4$ abundances observed in sub-Neptunes atmospheres from transmission spectroscopy with JWST are also shown for comparison. While equilibration blurs the impact of the formation location (given by the five groups) for H$_2$O, it remains for methane.}
  \label{Fig:Fig10_H2O_CH4}
\end{figure}

Figure \ref{Fig:Fig10_H2O_CH4} shows the H$_2$O and CH$_4$ abundance of the sub-Neptunes we form alongside retrieved H$_2$O and CH$_4$ abundances for the sub-Neptunes GJ 9827 d \citep{Piaulet+2024_GJ0927d}, TOI-270 d \citep{Felix+2025}, LHS 1140 b \citep{Damiano+2024}, TOI-732 c \citep{Rigby+2025}, K2-18 b \citep{Madhusudhan+2023_K2-18b}, and GJ 3470 b \citep{Beatty+2024}. We find that not including condensation or changing the temperature to 400 K only minimally affect the H$_2$O and CH$_4$ volume mixing ratios, with the lowest mass planets being affected the most.

For the nominal disk composition, the spread in H$_2$O abundance is small, especially for more massive planets, where the volume mixing ratio is close to 0.2 independent of where the planet formed. Because these planets all have subsolar C/O$_{\rm env}$ ratios and a significant portion of their atmosphere consists of oxygen, nearly all oxygen is already stored in H$_2$O for most of these planets. The C/O$_{\rm env}$ ratio thus primarily indicates the variance in carbon abundance as opposed to the oxygen abundance. This differs from the results of \citet{Werlen+2025b}, who find that sub-Neptunes formed within the water iceline have significantly larger envelope water mass fraction compared to those formed outside of the water iceline. The fact that the C/O$_{\rm env}$ ratio mainly reflects the carbon abundance is seen in the CH$_4$ abundance, in which most of this carbon is stored. For the nominal disk composition the group of planets that formed within the water iceline, group N1, can be clearly distinguished in the figure from those that formed outside of the water iceline, group N2, by the CH$_4$ abundance in the envelope of the planets. This is an important result: while the water mixing ratio is insensitive to formation location, the CH$_4$ mixing ratio is a clear diagnostics.

We compare our results to \citet{Steinmeyer+2026} and \citet{Werlen+2026}. Both studies provide the average abundances of CH$_4$ and H$_2$O in the atmosphere, whereas we analysed the mixing ratios at a pressure of 1 mbar and temperature of 300 K. \citet{Steinmeyer+2026} shows that the pressure and temperature conditions can significantly affect the CH$_4$, which should be kept in mind. Our results for the nominal disk composition for CH$_4$ largely agree with those of both studies, with planets formed outside of the water iceline having larger CH$_4$ abundances than those formed inside of the water iceline, although \citet{Werlen+2026} find higher CH$_4$ abundances of $\sim10^{-1}$ for planets formed outside of the water iceline. Our results for the H$_2$O abundance agree with neither study, with both finding that the H$_2$O abundance of planets formed outside of the water iceline is higher than that of planets formed inside of the water iceline, while we find no such relation. The differences could results from the different methods of determining the abundance. The difference could also be explained by us using different ranges of values for the elemental abundances as a result of our formation-based approach, or due to differences in the implementation of chemical equilibration. 

For the soot disks, there is also only a small spread in H$_2$O volume mixing ratio except for the lowest mass planets. Planets in group S2 have a slightly lower H$_2$O abundance than those in the other two groups, but it would be difficult to distinguish between them observationally. The group of planets formed within the sootline, group S1, can clearly be distinguished from the other ones based on the CH$_4$ abundance, which is much lower than that of the other groups, mainly due to its low C/O$_{\rm env}$ ratio. The group of planets formed between the sootline and water iceline, group S2, and the group formed outside of the water iceline, group S3, cannot be distinguished based on the CH$_4$ abundance. 

Comparing the abundances predicted by the model and those actually observed in sub-Neptunes, we find that the observed sub-Neptunes show a larger spread in H$_2$O abundance. However, this could be explained by condensation having a larger effect at colder temperatures or if a more complex atmospheric model with diffusion were considered. For example, \citet{Huang+2024} found significantly lower H$_2$O abundances for LHS 1140 b and K2-18b as a result of condensation. The H$_2$O atmospheric mass fraction of GJ 9827 d is best matched by planets formed with the nominal disk composition, while the H$_2$O abundance GJ 3470 b could be explained by either disk composition. For the CH$_4$ abundance most of the observed planets can be matched by both the nominal and soot disks, while the CH$_4$ abundance of LHS 1140 b and GJ 3470 b cannot be explained by either model.
 
\subsection{The inclusion of soot}
We tested the impact of soot on the composition of sub-Neptunes by testing disk compositions with and without soot. As mentioned before, in the case without soot 60\% of carbon is stored in amorphous carbon which (in our model) cannot be accreted into the envelope or sublimate in the disk, while for the case with soot it is treated a volatile species, with the sootline given by the saturation pressure coefficients of pyrene. It is important to note that we did not model the destruction of soot as done by \citep{Houge+2025_Soot} nor did we alter the distribution of soot in the disk  \citep{Pacetti+2025_DiskCompo}. The composition of the soot is based on the composition of meteoric organic material that was previously used by \citet{Bergin+2023_SootCompo}. It is unclear whether soot contains significant amounts of oxygen, nitrogen, and sulfur, or whether it consists purely of hydrogenated carbon phases. The meteoric data and observations of the interstellar medium (e.g. \citealp{Araki+2026_SulfurPAHs}) suggests that these additional elements are present (to an unknown degree) in denser environments, while observations of protoplanetary disks only detect hydrocarbons in the inner disk (e.g. \citealp{Arabhavi+2024_HydrocarbonDisk,MoralesCalderon+2025_HydrocarbonDisk,Patapis+2025_TWA27disc}), although this does not exclude the presence of other undetected species. If soot were to consist purely of hydrocarbon species, this would likely lead to oxygen, nitrogen and sulfur abundances in sub-Neptunes envelopes similar to those found for planets formed with the nominal disk composition. This would lead to N/O$_{\rm env}$ ratios similar to those of planets formed with the nominal disk composition, while the C/O$_{\rm env}$ and C/S$_{\rm env}$ ratios would increase compared to the planets formed in soot disks, due to oxygen and sulfur not being present in the soot in this case. \citetalias{Burn+2026}
provides additional analysis of the pathway of carbon through the disk. 

\subsection{Lack of atmospheric escape} \label{Sec:Atmospheric_escape}
In this work we modelled the formation of planets and the chemical equilibration that is expected to occur for sub-Neptunes. In our model we did not incorporate atmospheric escape, even though atmospheric escape is expected to have a significant impact on sub-Neptunes (e.g. \citealp{Jin+2014,Owen+2017_PhotoValley,Burn+2024_Photovalley}). For low enough core masses ($\sim$ 6 $M_\oplus$, \citealt{Mordasini2020,Hobson+2026}), photoevaporation would likely lead to a complete loss of H-He atmosphere for the planets formed within the water iceline, or sootline depending on the disk composition, which tend to have envelope mass fractions of $\sim$1 \% \citep{Owen+2017_PhotoValley,Owen2019_EscapeReview}. However, chemical equilibration could enrich these atmospheres and reduce their vulnerability \citep{Kubyshkina+2026}. For the sub-Neptunes, higher envelope mass fractions and high metallicity would render the effects of photoevaporation less extreme. 

Besides leading to lower envelope masses, atmospheric escape can also alter the elemental ratios in the envelope of a planet due to fractionation. The main effect of this is an increase in the metallicity since hydrogen and helium escape at much higher rates than heavier elements, which was shown by \citet{Valatsou+2026} for water-rich sub-Neptunes. This means that it is important to take atmospheric escape into account when using the atmospheric metallicity to determine the formation history of sub-Neptunes, namely for planets close to the radius valley \citep{Cherubim+2024}, although \citet{Burn2024_Mdwarf}, using potentially too simplistic classical estimates, argue that escape rates significant enough to affect large envelopes on sub-Neptunes lead to too large escape rates for fractionation to occur. The elemental ratios for heavier elements could get modified also, but to a much smaller degree. \citet{Louca+2025_EscapeInfluence} found that photoevaporation could lead to a maximal 12 \% decrease in the C/O ratio and up to a 27\% increase in the S/N ratio, although their analysis focused on a planet that was initially a super-Neptune. For most sub-Neptunes the effect on the elemental ratios will most likely be smaller, than for this extreme case. We find that the elemental ratios of sub-Neptunes formed with our model cover a significantly larger range, suggesting that atmospheric escape does not limit the ability to differentiate between formation pathways based on elemental ratios.

\subsection{Single embryo simulations}\label{sect:singleembryo}
In our simulations we only ran single embryo simulations, meaning that a single embryo was placed in the protoplanetary disk at the start of the simulation without other embryos being able to form. This was done both to limit the computation time and to be able to look for consistent patterns, even though it is clear that using a single embryo affects the mass and number of planets that form \citep{Emsenhuber+2021b}. The inclusion of additional embryos makes the planet formation process significantly more complex. Close encounters and scatterings can move planets inwards or outwards, which has a large effect on the material the planet can accrete. Collisions add another layer of complexity, with compositions consisting of multiple protoplanets, but also due to protoplanets likely losing a significant amount of envelope mass in collisions \cite{Denman+2020}. It has also been shown that planets formed further out can inhibit the growth of planets in the inner disk \citep{Danti+2025_OuterGiants} and the presence of gaps or planets can alter the abundances of volatile species in the inner disk and the composition of the planets that form \citep{Mah+2024_GapEffect,Eberlein+2024_MultiPlanetCompo}. The effect of the number of embryos has also already been tested with the Generation 3 Bern planet formation model by \citet{Emsenhuber+2021b}. They found that using multiple embryos leads to the formation of more planets of the mass range we consider at larger orbital distances. This is line with our findings that nearly all formed sub-Neptunes migrate to the inner disk edge in our single embryo simulations.

\section{Summary} \label{Sec:Summary}
\begin{figure*} 
\centering
   \includegraphics[width=17cm]{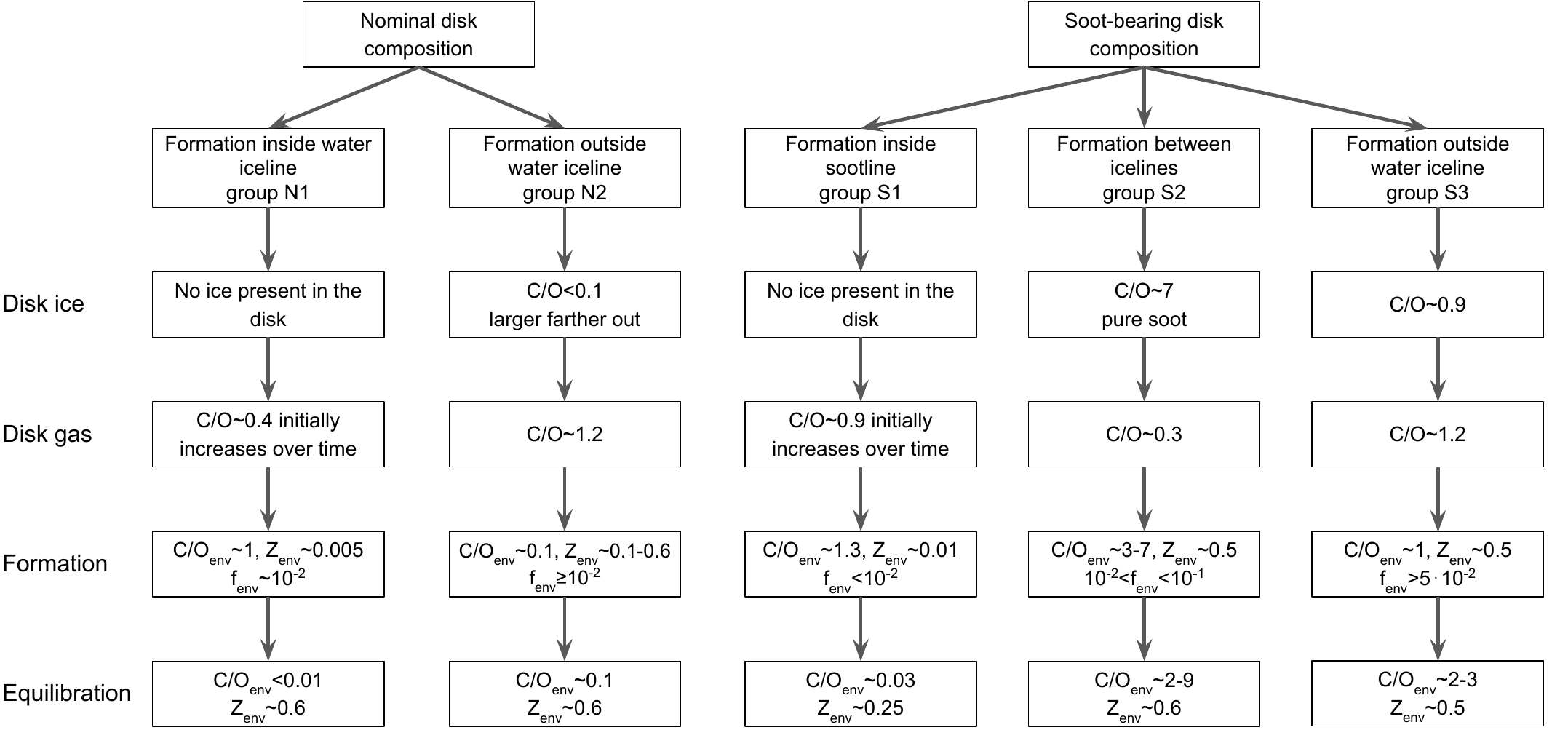}
     \caption{Overview of the C/O ratio and metallicity Z within the disk and the gaseous envelope of the formed planets before and after chemical equilibration. The results are shown for the nominal (two left columns) and the soot-bearing (three right columns) disk compositions. The two and three columns respectively correspond to different formation locations in the disk relative to the water iceline and the sootline.}
    \label{Fig:FigOverviewResults}
\end{figure*}

The first measurements of the atmospheric composition of sub-Neptunes via spectroscopic observations with JWST has opened new opportunities to investigate the formation of this frequent class of planets without a counterpart in the Solar System. However, their formation pathways remain poorly understood \citep{Mordasini+2024}.

In this study, we aimed at better connecting the present-day composition of sub-Neptunes to their formation. We thus modelled the formation of sub-Neptunes, focusing on the composition of the formed planets. We used the Generation 3 Bern model coupled to a new disk composition model that includes the drift and evaporation of pebbles (see Paper I). We analysed the role of the disk composition and the effect of entrapment on the resulting envelope composition. We combined the tracking of the planetary composition during formation with chemical interior-atmosphere equilibration. This made it possible  to study how the envelope composition of formed planets is altered in order to understand to what degree the imprints of formation are still present after equilibration. A graphical summary of our results is shown in Fig. \ref{Fig:FigOverviewResults}, and we briefly outline them as follows:

\begin{itemize}
    \item For the nominal disk composition (where 60\% of carbon is assumed to be in an amorphous form that is not dissolved into the envelopes when accreted with the planetesimals),  two main types of planets are formed depending on whether the planet formed within or outside of the water iceline. Before equilibration, planets formed within the water iceline have larger C/O ratios near 1, lower metallicities (stemming mainly from accreted nebular gas), and smaller envelope masses than planets that form outside of the water iceline. These latter planets have pre-equilibration C/O$_{\rm env}$ ratios around 0.1 and high Z envelopes stemming from dissolved accreted planetesimals. 
    \item The C/S$_{\rm env}$ and N/O$_{\rm env}$ ratio of planets formed with the nominal disk model shows a much larger variety than we find for the C/O$_{\rm env}$ ratio. Planets formed within the water iceline have significantly larger N/O$_{\rm env}$ ratios, around five, whereas the N/O$_{\rm env}$ ratios of planets that formed outside of the water iceline are closer to 0.1. There is no clear relation between the formation location and the C/S$_{\rm env}$ ratio.
    \item With the inclusion of soot as a volatile in the disk that can enrich the envelopes, the formed planets can be divided into three groups depending on where they formed. The groups of planets formed inside of the sootline and planets formed outside of the water iceline correspond to the groups of planets present for the nominal disk composition. A new group are planets formed between the two icelines. They accrete soot-rich planetesimals and thus have high metallicity atmospheres with high C/O$_{\rm env}$ ratios close to a value of three to seven (prior to equilibration). 
    \item The inclusion of soot changes the relation between the formation location and the elemental ratios C/S$_{\rm env}$ and N/O$_{\rm env}$. With the inclusion of soot, planets formed within the sootline have large C/S$_{\rm env}$ ratios, while planets formed further out have a lower ratio, close to a value of two. For the N/O$_{\rm env}$ ratio, the same pattern as for the disk compositions without soot can be seen, with planets formed within the sootline having the largest N/O$_{\rm env}$ ratios, close to ten; planets between the sootline and water iceline having lower values, around five; and planets formed outside of the water iceline having N/O$_{\rm env}$ ratios around one. 
    \item The effect of entrapment of higher volatility ices in lower volatility ones on the formed sub-Neptunes is limited, independent of the disk composition. The impact of entrapment on the C/O$_{\rm env}$ and C/S$_{\rm env}$ ratio is small, with only the amount of nitrogen accreted being significantly higher for planets formed with the nominal disk composition when entrapment is included, leading to an increase of the N/O$_{\rm env}$ ratio by a factor of three to ten.
    \item The impact of full chemical equilibration of the interior and the atmosphere is strong and complex. We find that chemical equilibration reverses the C/O$_{\rm env}$ ratio relation between planets formed inside and outside of the water iceline for the nominal disk model, with planets formed inside the water iceline having significantly lower post-equilibration C/O$_{\rm env}$ ratios ($\sim$$10^{-2}$) than those formed outside of the water iceline ($\sim$$10^{-1}$) after equilibration, even though the C/O$_{\rm env}$ ratio decreases during equilibration for both groups. Chemical equilibration has a significantly larger effect on planets with small envelope mass fractions, with planets with larger envelope mass fractions retaining their envelope C/O$_{\rm env}$ ratio after equilibration.
    \item The effect of chemical equilibration when soot is included differs significantly from the case without soot. The effect of equilibration on planets formed within the sootline is less extreme compared to planets formed within the iceline when soot is not included. These planets have a post-equilibration C/O of about 0.03. For planets forming outside, when soot is included, the equilibration can lead to an increase in the C/O$_{\rm env}$ ratio, instead of just a decrease. This effect is strongest for planets formed outside of the water iceline, which makes it harder to distinguish planets formed between the sootline and water iceline from planets formed outside of the water iceline.
    \item We find that chemical equilibration has a strong impact on the envelope metallicity as well, lowering the overall spread in values increasing the metallicity to about 0.6 for planets formed with the nominal disk composition and for planets formed between the sootline and water iceline. The metallicity of planets formed within the sootline only increases to about 0.25 due to less oxygen outgassing into the envelope for these planets. The metallicity of planets with large envelope fractions formed outside of the water iceline decreases slightly due to oxygen moving from the envelope into the interior during equilibration.
    \item We find that while the formed sub-Neptunes can be separated into well-defined groups, much diversity still exists in each of the groups. The effects of disk compositions with different fractions of amorphous carbon and soot, planets only going through partial equilibration, atmospheric evolution, and interactions with other planets in the system will likely all lead to an additional increase in the diversity of atmospheric compositions. 
\end{itemize}
We found clear relationships between the formation history and the envelope composition of sub-Neptunes after chemical equilibration, demonstrating that chemical equilibration does not completely obscure a planet's formation location, although the impact of equilibration needs to be considered. Further research is necessary to better understand protoplanetary disk composition, the role of soot in disks, the dissolution of accreted materials into planetary envelopes, the efficiency and parameters of chemical equilibration, and the effect of interior mixing. The data JWST will continue to provide on the composition of protoplanetary disks and planetary envelopes will aid our understanding of these topics. 

\begin{acknowledgements}
J.P and C.M. acknowledge the support from the Swiss National Science Foundation under grant 200021\_204847. D.J.B. and P.S. were supported by the Swiss State Secretariat for Education, Research and Innovation (SERI) under contract No. MB22.00033, a SERI-funded ERC Starting grant ‘2ATMO’. R.B. acknowledges the financial
support of the Observatoire de la Côte d’Azur via the Poincaré fellowship.
\end{acknowledgements}

%
%

\bibliographystyle{aa}
\bibliography{bibliography.bib}

\begin{appendix}
\section{Chemical equilibrium model}
\label{app:extra_equilibration}
To supplement the overview of the chemical equilibrium model in Section~\ref{Sec:Chem_eq}, we provide a complete description here. The chemical equilibrium model consists of two separate equilibrium models (subsystem models, i.e. \texttt{Atmodeller} and \texttt{Mcmodeller}) that interact via a coupling module that controls oxygen exchange (hereinafter `coupler').

\subsection{Subsystem model 1: Envelope--mantle equilibration with \texttt{Atmodeller}}
The first subsystem model is solved using \texttt{Atmodeller}, which is extensively documented in \citet{Bower2025}. This model specifically deals with the volatile partitioning between the envelope and silicate mantle and hence considers the following 13 envelope species: O$_2$, NO, SO, SO$_2$, SO$_3$, S$_2$, H$_2$, H$_2$O, He, CO, CO$_2$, CH$_4$, and N$_2$. Of these species, the following six are able to dissolve into the silicate mantle according to their solubility: H$_2$ \citep{HWA12}, H$_2$O \citep{DSH95}, He \citep{JWB86}, CO \citep{YNN19}, CO$_2$ \citep{DSH95}, and CH$_4$ \citep{AHW13}. All gas species were assumed to behave ideally. Given the chosen gas and dissolved species, \texttt{Atmodeller} assembles a reaction network and mass balance constraints to allow numerical solution of the abundance of all species in its considered reservoirs, subject to the following constraints:

\begin{enumerate}
    \item Surface temperature, $T_{\rm surf}$ (fixed);
    \item Radius of the condensed planet, $R_{\rm surf}$ (fixed);
    \item Element abundances excluding oxygen (fixed);
    \item Condensed-planet mass $M_{\rm p}$ (updated);
    \item Metallic core mass fraction (updated); and
    \item Oxygen fugacity ($f_{\rm O_2}$) relative to the iron-w\"{u}stite buffer ($\Delta$ IW) (updated).
\end{enumerate}

Here `fixed' and `updated' denote quantities that are fixed or updated during the overall process of chemical equilibrium as regulated by the coupler (Section~\ref{app:coupler}), respectively. The surface temperature (1) is fixed at 3000 K and the radius of the condensed planet (2) is set to the post-formation radius of the astrophysical core. The radius is used to compute the surface pressure, which regulates dissolution at the envelope--mantle interface: $P_{\rm surf}=M_{\rm env}g/(4 \pi R_{\rm surf}^2)$, where $M_{\rm env}$ is the mass of the gas envelope (excluding dissolved species) and $g = GM_{\rm p}/R_{\rm surf}^2$ is the surface gravity. Both are updated quantities: $M_{\rm env}$ depends on the mass of oxygen in the envelope, and $g$ depends on the condensed-planet mass $M_{\rm p}$. This assumes a thin atmosphere, i.e.\ that the envelope's vertical extent is small compared to $R_{\rm surf}$ so that the variation of gravity with height can be neglected; this assumption is not strictly satisfied for massive H$_2$-dominated envelopes and should be relaxed in future work.

The volatile inventory of the envelope at the end of formation provides the total budget of each element except oxygen (3). Since the formation model does not consider dissolution, this budget is initially entirely in the envelope, but is redistributed between the envelope and mantle by \texttt{Atmodeller} according to the solubility laws. The total of each element (gas plus dissolved) is conserved, and these elements are not exchanged with \texttt{Mcmodeller}. The envelope oxygen from the formation model is instead combined with the oxygen in the astrophysical core to form the total oxygen budget of the planet, which is partitioned between the subsystem models by the coupler (Section~\ref{app:coupler}).

The remaining three quantities are updated at each coupler iteration as part of the overall equilibrium solve: the mass of the planet (4), the metallic core mass fraction (5), and the oxygen fugacity ($f_{\rm O_2}$) relative to the iron-w\"{u}stite buffer (IW) \citep{H21} (6). The planet mass and core mass fraction together constrain the mass of the reservoir into which the soluble volatile species dissolve (i.e. a fully molten silicate mantle, assuming a melt fraction of unity). The chemistry of the silicate mantle plays no direct role in the dissolution process, other than through \emph{a priori} specification of solubility laws that are calibrated for a particular composition (usually basalt, for which experimental calibration data are most prevalent). The final updated quantity, $f_{\rm O_2}$, communicates the redox state of the interior to the envelope, while the amount of oxygen exchanged between the subsystem models is determined by the coupler through oxygen mass balance (Section~\ref{app:coupler}).

\subsection{Subsystem model 2: Core--mantle equilibration with \texttt{Mcmodeller}}

The second subsystem model is solved using \texttt{Mcmodeller}, which distributes elements between the silicate mantle (six oxides)---Al$_2$O$_3$, CaO, MgO, NiO, SiO$_2$, and FeO, where sulfur is additionally treated stoichiometrically as SO; and the metallic core (five elements)---Fe, Ni, Si, S, and O. We note again that the only element exchanged between the subsystem models is oxygen since it moderates both the formation of mantle oxides as well as volatile species in the envelope. Similar to \texttt{Atmodeller}, \texttt{Mcmodeller} is a thermochemistry model that requires the following constraints:

\begin{enumerate}
    \item Core--mantle interface temperature, $T_{\rm cmb}$ (fixed);
    \item Core--mantle interface pressure, $P_{\rm cmb}$ (fixed);
    \item Abundances of Fe, Ni, Si, S, Mg, Al, and Ca (fixed); and
    \item Abundance of oxygen (updated).
\end{enumerate}

The core--mantle interface temperature and pressure set the thermodynamic condition that regulates the metal--silicate partitioning of Fe, Ni, Si, S, and O between the silicate mantle and metallic core; this condition is 4200 K and 100 GPa, with the values essentially constrained by the uppermost end of physically reasonable extrapolation from the fits of experimental partitioning data. Element abundances excluding oxygen are directly informed by the formation model that constrains elemental delivery to the (astrophysical) core; these are prescribed once at the start of the equilibrium solution process and are not updated during the iterative solve. Other elements delivered to the astrophysical core (H, C, N, and minor elements) are not considered by \texttt{Mcmodeller} and are therefore excluded from the equilibrium calculation.

\texttt{Mcmodeller} computes the abundance of all species in the two considered reservoirs (mantle and metallic core) given the aforementioned constraints, and in doing so also constrains the mass of each reservoir. To do this, element partitioning is described as an exchange reaction involving Fe \citep[Equation~29,][]{Sossi2025} coupled with mass balance considerations \citep[Equations~30, 31, and 32,][]{Sossi2025}. Parameters for the metal--silicate partitioning exchange reactions are provided in \citet[][Table 3]{Sossi2025}, except for S, for which we assume strongly siderophile behaviour with a constant (temperature- and pressure-independent) equilibrium constant, $\log_{10}K = 1.5$. Further model details are presented in \citet[][Section 5.2]{Sossi2025}. From the equilibrium solution, three quantities are passed to \texttt{Atmodeller} via the coupler: the mass of the condensed planet (mantle plus metallic core), the metallic core mass fraction, and the oxygen fugacity, which is computed from the Fe--FeO equilibrium as $\Delta{\rm IW} = 2\log_{10}(x_{\rm FeO}/x_{\rm Fe})$, where $x_i$ denotes the mole fraction of species $i$ in its respective phase, assuming ideal mixing of FeO in the silicate mantle and Fe in the metallic core.

A relevant implementation detail pertains to lithophile elements, which, by definition, may reside only in the silicate mantle. Hence, through the choice of mantle oxides containing only lithophile elements (i.e. Al$_2$O$_3$, CaO, and MgO), a minimum mantle oxygen budget is required based on their stoichiometry. This minimum, together with the total oxygen budget of the planet, bounds the range over which the coupler partitions oxygen between the subsystem models in search of an equilibrium solution.

\subsection{Coupler}
\label{app:coupler}

The coupler drives the overall chemical equilibrium model by partitioning the total oxygen budget of a planet between the condensed interior (\texttt{Mcmodeller}) and the envelope/dissolved species (\texttt{Atmodeller}). For a trial partitioning, \texttt{Mcmodeller} solves for metal--silicate equilibrium at the core--mantle boundary ($T_{\rm cmb}$, $P_{\rm cmb}$), which determines the oxygen fugacity, $\Delta{\rm IW}$, from the Fe--FeO equilibrium, as well as the mass of the condensed planet and its core mass fraction. These are passed to \texttt{Atmodeller}, which imposes the same $\Delta{\rm IW}$ at the envelope--mantle interface, evaluated at $T_{\rm surf}$ and $P^\circ = 1$\,bar (standard state pressure), and uses the mantle mass to compute volatile dissolution. Imposing the same $\Delta{\rm IW}$ at both interfaces assumes that the redox state of the mantle, expressed relative to the IW buffer, is preserved between the core--mantle and envelope--mantle interfaces; the absolute $f_{\rm O_2}$ nevertheless differs between the two interfaces because the IW buffer itself depends on temperature and pressure. The partitioning is iterated until oxygen mass balance is satisfied within numerical tolerance, i.e. the oxygen in the envelope and dissolved species computed by \texttt{Atmodeller} equals the total oxygen budget minus the oxygen retained in the mantle and metal core by \texttt{Mcmodeller}.

The oxygen partitioning is parameterised by a single unknown per planet, which is mapped through a logistic function to an interior (mantle plus metal core) oxygen mass that lies between the minimum required by the lithophile oxides and the total oxygen budget of the planet. The mass balance residual is formulated in logarithmic space and solved with a Newton method \citep{optimistix2024}; relative and absolute tolerances of $10^{-6}$, where the Jacobian is obtained by automatic differentiation through the nested equilibrium solves using JAX \citep{jax2018github}. All planets from the formation model are solved simultaneously as a batch.

\section{Additional elemental ratios}

\subsection{Compositions resulting from formation} \label{Sec:AppendixForm}
\begin{figure}
  \resizebox{\hsize}{!}{\includegraphics{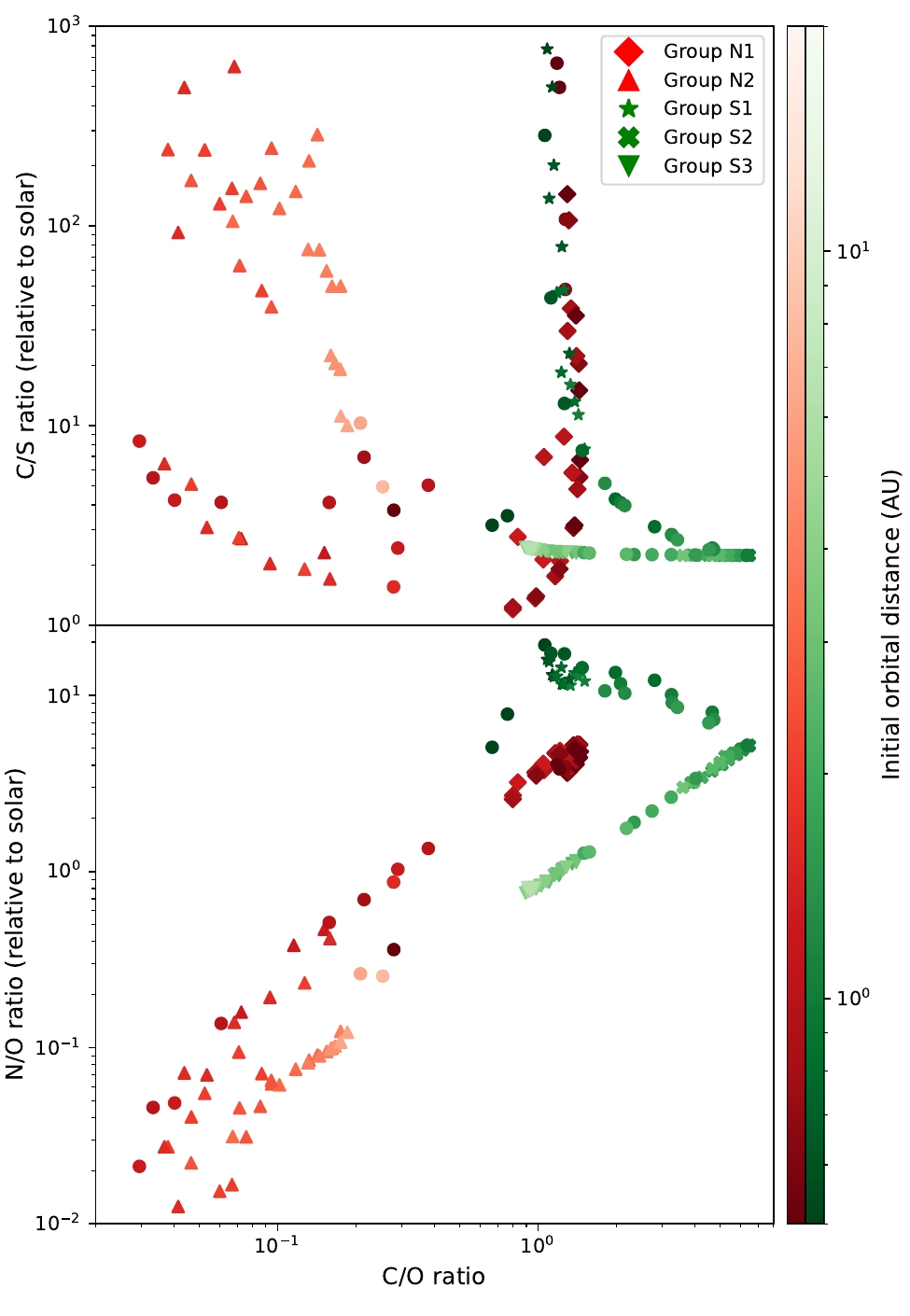}}
  \caption{C/S$_{\rm env}$ and N/O$_{\rm env}$ ratio as a function of the C/O$_{\rm env}$ ratio for both the nominal (red) and soot-bearing (green) disk compositions after the formation stage.}
  \label{Fig:FigA1_CS+NOvsCOratio}
\end{figure}

In Sect. \ref{Sec:Results} the C/S$_{\rm env}$ and N/O$_{\rm env}$ ratios are presented separately from the C/O$_{\rm env}$ ratio. Since the C/O$_{\rm env}$ is still one of the most important observational parameters for exoplanetary atmospheres, Fig. \ref{Fig:FigA1_CS+NOvsCOratio} shows the C/S$_{\rm env}$ and N/O$_{\rm env}$ ratios as a function of the C/O$_{\rm env}$ ratio for sub-Neptunes formed with the nominal and soot-bearing disk compositions, even though this figure shows no new additional information. 

\subsection{Composition after chemical equilibration} \label{Sec:AppendixEqui}
\begin{figure}
  \resizebox{\hsize}{!}{\includegraphics{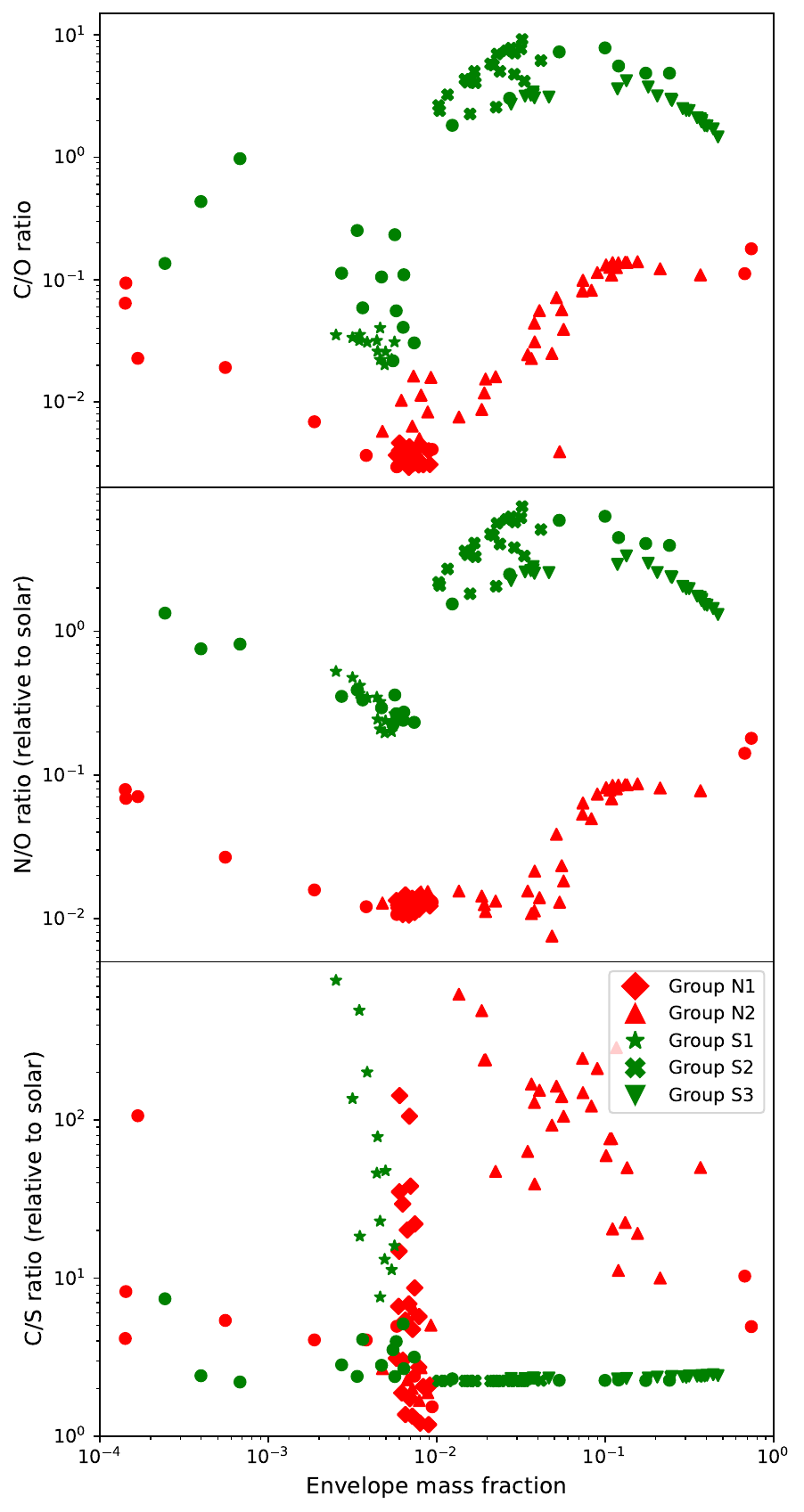}}
  \caption{C/O$_{\rm env}$, C/S$_{\rm env}$, and N/O$_{\rm env}$ ratios after chemical equilibration for both the nominal (red) and soot-bearing (green) disk compositions.}
  \label{Fig:FigA2_CO+NO+CSratios_equilibration}
\end{figure}

In Sect. \ref{Sec:Results_chem_eq} the analysis of how chemical equilibration changes planetary atmospheres focusses on the effects of chemical equilibration on the different groups of planets based on formation location to condense the amount of information present. Figure \ref{Fig:FigA2_CO+NO+CSratios_equilibration} shows the C/O$_{\rm env}$, C/S$_{\rm env}$, and N/O$_{\rm env}$ ratios after chemical equilibration for both the nominal and soot-bearing disk compositions. This allows for direct comparisons with Fig. \ref{Fig:Fig7_CO+NOratios_entrapment} showing the same ratios after the formation stage, facilitating more in depth analysis for individual planets and a clear understanding of the diversity within the groups of planets after chemical equilibration. 

\section{Additional planet properties after equilibration} \label{App:ExtraEquilibration}

\subsection{Core composition}
\begin{figure}
  \resizebox{\hsize}{!}{\includegraphics{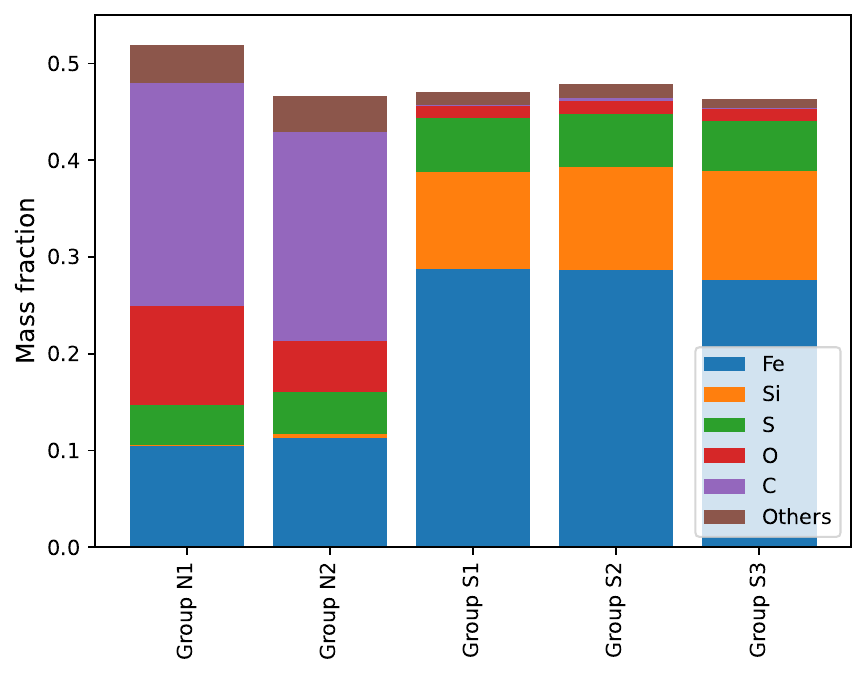}}
  \caption{Mass fractions of elements in the core after equilibration for the groups of planets. The total mass fraction indicates the average core mass fraction of the planets in the groups.}
  \label{Fig:CoreCompo}
\end{figure}

Figure \ref{Fig:CoreCompo} shows the elemental abundances in the core for the different groups of planets after chemical equilibration. Planets formed with the nominal disk composition have a large fraction of carbon in their core. This is the result of 60 \% of the carbon in the disk being a refractory form for this model. This is accreted onto the core and does not participate in equilibration. If the partitioning of carbon is considered, a significant amount of carbon would likely partition into the mantle and possibly partly into the envelope.

\subsection{Gas pressures}
\begin{figure*} 
\centering
   \includegraphics[width=17cm]{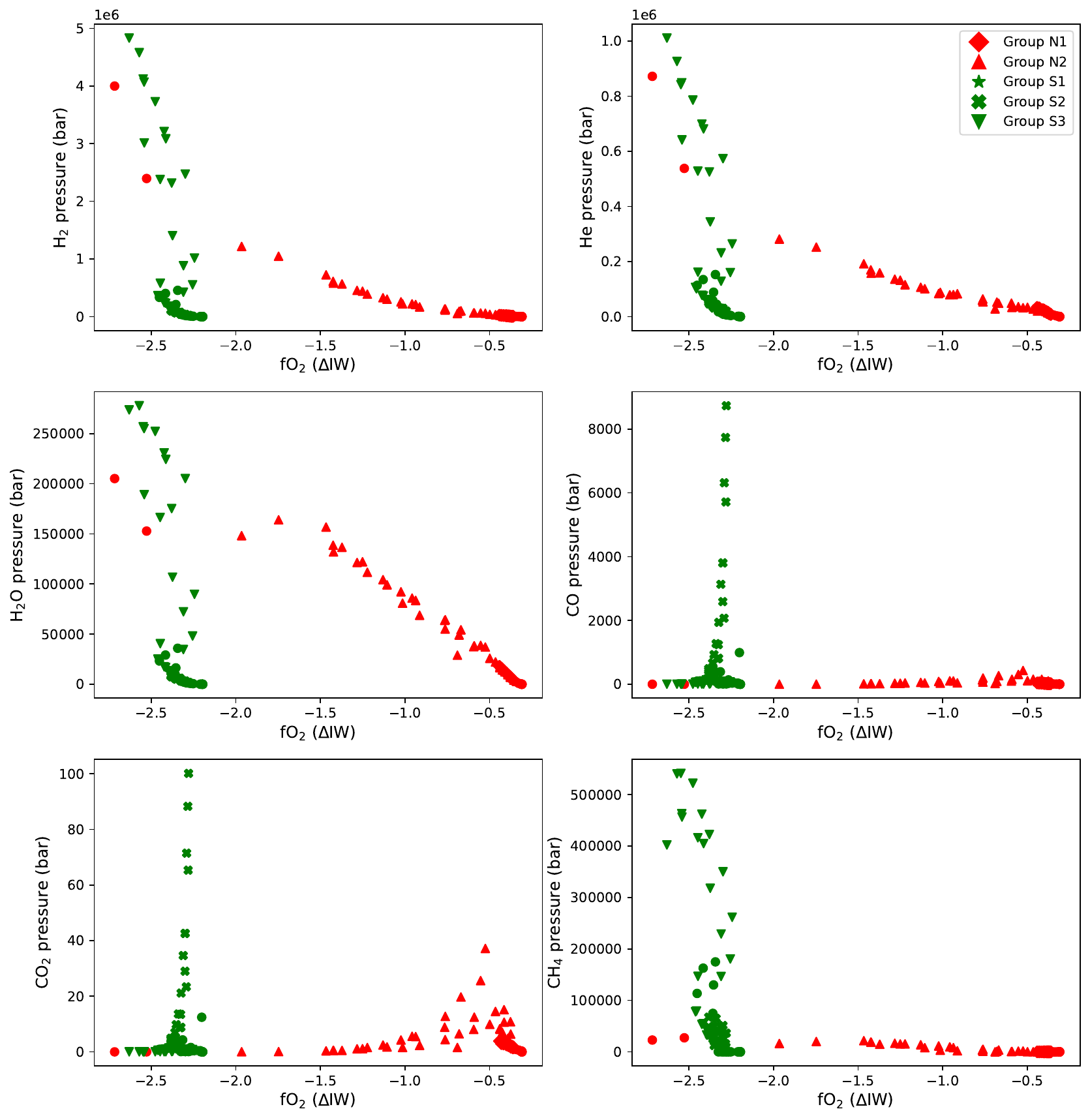}
     \caption{Gas pressures in the envelope for different species in the envelope for both the nominal (red) and soot-bearing (green) disk compositions. Due to their lower envelope masses and similar oxygen fugacity, planets in groups S1 and S2 mostly overlap. Planets in group N1 and S1 cluster together at similar oxygen fugacities and gas pressures.}
    \label{Fig:GasPressures}
\end{figure*}

Figure \ref{Fig:GasPressures} shows the gas pressures for species in the envelope as a function of the oxygen fugacity after chemical equilibration. The gas pressure of CO, CO$_2$, and CH$_4$ is significantly higher for planets formed in soot-bearing disks, which can be explained by these planets having larger C/O$_{\rm env}$ ratios. Planets in group N1 and S1 tend to cluster together, due to their low envelope masses.

\end{appendix}
\end{document}